\documentclass[
  aps,prx,reprint,
  superscriptaddress,
  longbibliography,
  nofootinbib,
  amsmath,amssymb,
  floatfix
]{revtex4-2}

\usepackage{graphicx}%
\usepackage{booktabs}%
\usepackage{xcolor}%
\usepackage{textcomp}%
\usepackage{siunitx}%
\DeclareSIUnit\gauss{G}%
\usepackage{latexml}
\iflatexml\else
\usepackage{tikz}%
\usetikzlibrary{arrows.meta}%
\usepackage{pgfplots}%
\pgfplotsset{compat=1.18}%
\usepgfplotslibrary{groupplots,fillbetween}%
\fi
\usepackage[colorlinks=true,allcolors=blue!60!black]{hyperref}%

\newif\ifslacmark
\slacmarkfalse
\definecolor{slacmarkcolor}{HTML}{0B5394}

  {\par\ifslacmark\color{slacmarkcolor}\fi\ignorespaces}%
  {\par}

\newif\ifunrevmark
\unrevmarkfalse
\definecolor{unrevcolor}{HTML}{6A1B9A}

\begin{document}

\title{Unlocking Agentic AI for Autonomous Accelerator Tuning and Complex Task Orchestration: Experimental Demonstration of New Capabilities Across Three Facilities}

\author{Gianluca Martino}
\email[Contact: ]{gmartino@lbl.gov}
\altaffiliation{contributed equally}
\affiliation{Lawrence Berkeley National Laboratory, Berkeley, California 94720, USA}

\author{Zhe Zhang}
\email[Contact: ]{zhezhang@slac.stanford.edu}
\altaffiliation{contributed equally}
\affiliation{SLAC National Accelerator Laboratory, Menlo Park, California 94025, USA}

\author{Zihan Zhu}
\affiliation{SLAC National Accelerator Laboratory, Menlo Park, California 94025, USA}

\author{Ryan Roussel}
\affiliation{SLAC National Accelerator Laboratory, Menlo Park, California 94025, USA}

\author{Zack Buschmann}
\affiliation{SLAC National Accelerator Laboratory, Menlo Park, California 94025, USA}

\author{Sean Gasiorowski}
\affiliation{SLAC National Accelerator Laboratory, Menlo Park, California 94025, USA}

\author{Juan~Pablo Gonzalez-Aguilera}
\affiliation{SLAC National Accelerator Laboratory, Menlo Park, California 94025, USA}

\author{Kirk Iliev}
\affiliation{Lawrence Berkeley National Laboratory, Berkeley, California 94720, USA}

\author{Dylan Kennedy}
\affiliation{SLAC National Accelerator Laboratory, Menlo Park, California 94025, USA}

\author{Samuel Klein}
\affiliation{SLAC National Accelerator Laboratory, Menlo Park, California 94025, USA}

\author{Simon C.~Leemann}
\affiliation{Lawrence Berkeley National Laboratory, Berkeley, California 94720, USA}

\author{Ryan Loney}
\affiliation{SLAC National Accelerator Laboratory, Menlo Park, California 94025, USA}

\author{Aaron Reed}
\affiliation{SLAC National Accelerator Laboratory, Menlo Park, California 94025, USA}

\author{Thorsten Hellert}
\affiliation{Lawrence Berkeley National Laboratory, Berkeley, California 94720, USA}

\author{Daniel Ratner}
\affiliation{Thomas Jefferson National Accelerator Facility, Newport News, Virginia 23606, USA}

\author{Auralee~L. Edelen}
\affiliation{SLAC National Accelerator Laboratory, Menlo Park, California 94025, USA}

\date{\today}

\begin{abstract}

 Autonomous AI agents built on large language models have begun to carry out scientific work, but they are not generally trusted to control large experimental facilities, such as particle accelerators. At accelerators, a major challenge still centers around optimally adjusting the many controllable settings to achieve and maintain high-quality beam delivery for experiments (a process colloquially referred to as ``machine tuning'').  Substantial work over the past decade has demonstrated that automatic optimization / control algorithms can now outperform manual human-driven tuning on well-posed subproblems. However, the algorithm execution is only one part of the process, and everything else around it is still conducted manually: assessing the machine state, deciding what to tune and when, setting up each run appropriately in the deployed software (with many algorithm hyperparameter choices to make), and evaluating / acting on the result. The net effect is that there is substantial overhead to using the suite of available tuning algorithms in a fast-paced control room setting, thus reducing their effective use in day-to-day operation and leaving potential performance gains on the table. We call this the ``orchestration gap.'' In this work, we close this gap by linking a language model agent to well-validated tuning tools already in use in accelerators. The agent, built on the Osprey framework, reasons over live machine state, documentation, and operational history to configure, supervise, and interpret tuning runs. This division of labor, a reasoning agent gated by human approval on top of trusted domain tools, offers a route to autonomous operation of major experimental facilities.  We demonstrate this approach for distinct tasks at three facilities: free-electron laser pulse intensity tuning at LCLS, injector startup at FACET-II, and continuous agent monitoring and intervention planning / execution at the ALS injector.  In each case the beam quality and tuning speed are comparable to or exceed operator-level performance. In the process, we also show several first-of-their-kind experimental demonstrations of novel capabilities for agent-driven autonomous accelerator control: (1) natural-language-driven configuration of complex optimization software and algorithms to improve ease of use in the control room and enable improved beam delivery performance, (2) agent-driven orchestration of multiple different tuning tasks, in this case applied to injector startup, and (3) autonomous agent-driven monitoring, assessment, and intervention planning for facility operation. In short, we experimentally demonstrate several novel capabilities in autonomous particle accelerator tuning enabled by agentic AI, to our knowledge for the first time. Furthermore, we do so across three accelerator systems, using the same agentic framework and software tools at each, and we demonstrate facility performance improvements in each case.

\end{abstract}

\maketitle

\section{Introduction}\label{sec:intro}

Particle accelerators are among the most complex engineered systems in the world and serve a myriad of high-impact applications across science, industry, and medicine. Large accelerator-based scientific user facilities need to be set up quickly, reliably, and precisely to deliver beams to experiments. Improved beam delivery is needed to minimize down-time, maximize scientific throughput, and enable the next generation of scientific experiments relying on new capabilities in beam generation and control. This remains an enormous challenge due to the size and complexity of accelerators and the level of precision control required for modern accelerator-based science experiments. 

In the face of this challenge, AI has the potential to radically transform the way accelerator-based facilities are operated, making experiments that were previously intractable feasible and making routine beam delivery faster and more reliable. The complexity and impact of large experimental facilities also make them compelling proving grounds for autonomous AI in the physical world. 

In this work, we report first-of-their-kind demonstrations of agent-driven autonomous tuning and performance improvement at three major accelerator user facilities: the Linac Coherent Light Source (LCLS), the Advanced Light Source (ALS), and the Facility for Advanced Accelerator Experimental Tests-II (FACET-II).

\subsection{The Status Quo and the Orchestration Gap}
Currently, particle accelerators are brought online and kept at optimal performance by expert operators. This work is challenging and time-consuming, and every hour spent on start-up or recovering performance is an hour taken from the scientific experiments. Exacerbating this, some accelerators must deliberately switch operating modes for different users, requiring re-tuning the entire machine. The outcomes in terms of reliability of delivered beam quality also vary: the  machine itself is a time-varying system that does not have fully reproducible behavior day-to-day, and the speed and quality of beam tuning also depends on which experts happen to be on shift.

ML-based optimization/control, numerical optimization, and traditional control/feedback routines have demonstrated improvements in the speed and quality of accelerator tuning, and mature frameworks such as Xopt~\cite{ref:xopt} now routinely outperform manual tuning on well-posed subproblems~\cite{ref:edelen-review,ref:xopt-bo}.
But these optimization and control algorithms are effective only for a subset of tasks required for machine operation.  The remaining challenges are what we call the \emph{orchestration gap}. 
Tasks surrounding individual optimization/control runs require reasoning: assessing the machine state; deciding whether tuning is needed at all; choosing what to tune, when, and in what order; setting up each optimization/control run correctly (variables, objective, constraints, algorithm, hyperparameters); and assessing and acting on the result. Furthermore, expert operators currently use a myriad of different tools when running an accelerator, linking together routine scripts for taking measurements, reasoning about various diagnostic information for different tasks, and choosing when to use different interventions. Thus, improving the optimization/control algorithms alone is not sufficient for maximizing the speed and quality of beam delivery in practice. This is a major barrier for autonomous accelerator operation: the optimization engines are powerful when set up correctly, but setting them up and using them effectively is still in many cases time-consuming and requires expert judgment. 

Orchestration tasks in this case involve reasoning, and this is exactly the kind of work where large language models (LLMs) have recently made progress. Across the sciences, LLM-driven agents that plan and then call specialized tools have begun to carry out research work themselves: they have designed and run chemistry experiments on robotic hardware~\cite{ref:coscientist}, solved synthesis tasks by calling domain tools~\cite{ref:chemcrow}, operated an autonomous materials-synthesis laboratory~\cite{ref:alab}, and drafted complete machine-learning studies~\cite{ref:ai-scientist}.

The same pattern has begun to reach the accelerator field: natural-language tuning of an accelerator has been studied in simulation~\cite{ref:kaiser-llm}, and agentic architectures for accelerator operations have been proposed~\cite{ref:sulc-agentic,ref:osprey,ref:tennant-vision} and tested in certain operations tasks, such as searching the logbook, analyzing historical archived data, and creating measurement scripts~\cite{ref:gaia,ref:hellert-multistage,ref:moat}. But thus far, to the best of our knowledge, autonomous orchestration of complex accelerator tuning tasks has not been demonstrated experimentally. 

\subsection{Previous Work in Language Models and Agents in Accelerator Facility Operations}\label{subsec:related}
In particle accelerators, LLMs initially were used to synthesize written materials and provide question-answer interfaces for users. 
Domain-adapted models such as PACuna~\cite{ref:pacuna} and AccPhysBERT~\cite{ref:accphysbert} showed that fine-tuning on the accelerator literature yields useful technical question answering and domain-specific text embeddings, and GAIA~\cite{ref:gaia} coupled an LLM to a machine control system as an operator assistant.
Later work studied in simulation how an LLM could help tune a machine: given a natural-language task description, the model reads back beam measurements and proposes setpoints directly~\cite{ref:kaiser-llm}. However, this work also showed that at the time an LLM proposing setpoints did not match the performance of dedicated optimization algorithms.

Further work outlined how reasoning agents could be organized around an accelerator~\cite{ref:sulc-agentic}, and Osprey~\cite{ref:osprey} brought this into a  production framework, now deployed in accelerator control rooms and at beamlines~\cite{ref:moat,ref:osprey-bl531}. On this basis, an agent at the ALS has autonomously planned and executed multi-stage physics analyses, translating a natural-language request into archive queries and Python scripts that carry out measurements, and cutting analysis preparation time by two orders of magnitude~\cite{ref:hellert-multistage}.
Beamline science is moving in parallel: VISION at NSLS-II puts a natural-language interface over instrument control and data acquisition at a synchrotron beamline~\cite{ref:vision}, agents at the Advanced Photon Source operate an X-ray nanoprobe under human supervision while learning from operator feedback~\cite{ref:instrument-agents}, and the Lightfall platform exposes ALS beamline control through an interface built to be driven by LLM agents~\cite{ref:lightfall}. Position papers now sketch fully autonomous, AI-native particle  accelerators organized around reasoning agents~\cite{ref:tennant-vision}.

\subsection{Contributions: Three Experimental Demonstrations of Novel Autonomous Startup and Tuning Capabilities}

In this work, we experimentally demonstrate agent-driven autonomous tune-up at three facilities, to our knowledge for the first time. We use the same agentic framework and software tools at each, and demonstrate facility performance improvements in each case (in terms of speed and/or quality of beam delivery). These demonstrations include:
\begin{itemize}

    \item Free-electron laser (FEL) tuning from a natural-language command at the Linac Coherent Light Source (LCLS) including autonomous algorithm setup, autonomous algorithm hyperparameter selection, and conducting tuning campaigns across the entire linac for improved FEL performance;
    \item Autonomous injector startup and tuning under beam charge changes at FACET-II, linking together six distinct individual tasks; 
    \item Autonomous agent monitoring, evaluation, planning and plan execution for injector operation at the Advanced Light Source (ALS).
\end{itemize} 

\noindent 
These contributions each highlight three different steps on the path toward agent-driven autonomy: 
\begin{enumerate}
    \item \textbf{Enabling rapid configuration of advanced tuning tools through natural language interfaces, including previously inaccessible use cases.} The LCLS demonstrations show that a natural language command can be used to successfully set up and run highly varied, complex tuning processes. The tuning task is described in intuitive natural language, and the agent translates it to execute with existing well-validated optimization tools (Badger and Xopt). The agent also leverages historical machine data and facility context to guide decision-making. We also demonstrate agent-driven hyperparameter tuning for ML and feedback-based tuning algorithms, resulting in improved algorithm performance and increased practical usability. In one case, the hyperparameter tuning enables us to use a theoretically appealing algorithm for high-dimensional tuning and drift compensation that previously was too complicated to practically deploy in routine operation. Finally, FEL pulse intensity tuning at LCLS is often split into smaller sub-problems grouped by magnet location in the machine, due to the high dimensionality and sensitivity of the system. However, splitting the problem this way leaves performance on the table. We demonstrated the ability of an agent to autonomously plan and run a high-dimensional tuning campaign, spanning quadrupole magnets from the injector through the entrance to the undulator. This type of tuning can yield improved FEL performance, but is not typically done in practice due to the complexity of setting it up manually. 
    
    These new capabilities resolve long-standing barriers to the use of advanced ML-based tuning tools in the control room day-to-day, by reducing the complexity of  setting up an effective optimization algorithm with appropriate hyperparameters in the face of continually changing LCLS operating modes. In each case, the agent-driven tuning was also able to achieve equivalent or higher FEL pulse intensity than the operator baseline.  We did not do a 1-1 comparison with manual tuning speed; however, based on past experience the total execution times (including agent prompting and thinking time as well as optimization time) were on par with or better than manual tuning. 
    
    \item \textbf{Autonomous orchestration of multiple injector startup tasks.} The FACET-II demonstration highlights the power of the agentic system to chain together and reason about the entire sequence of tasks required for startup and reconfiguration of the injector. The FACET-II injector requires multiple tasks for initial startup and charge changes:  laser alignment, Schottky timing, beam steering, emittance tuning, energy spread minimization, and cavity phasing. Each of these requires reasoning over different observables to decide when a given task is sufficiently completed. Metrics often cannot be reduced to a simple deterministic convergence criterion and must be balanced with other operational needs (such as delivery time vs. quality). The agentic system was able to configure and use the tools available through Xopt for each step in tune-up and seamlessly move between these. This brings typical injector startup down from 1-2 hours of laborious operation by experts to approximately 15-25 minutes.
    
    \item \textbf{Autonomous performance assessment, intervention planning, and plan execution.} The ALS demonstration showed that an agent can use information about the existing machine performance to decide whether additional tuning is needed, plan an appropriate set of procedures to make the required improvements, and execute the plans. In the session reported here, the agent assessed the machine from charge measurements along the injector chain; composed an optimization plan with variables, bounds, and algorithm choice; and dispatched it for approval. It was able to raise the beam charge by a factor of 2.2 in 30 iterations. This agent-planned tuning took a few minutes. Manual tuning by an operator also takes a few minutes in the best case, but it can take hours, depending on the complexity of the situation and the skill of the operator. A follow-up plan proposed by the system found no further improvement was likely, ending the run. This type of reasoning-driven assessment and intervention opens the door toward autonomously running agents that monitor performance and intervene only when appropriate.

\end{enumerate}

These cases demonstrate experimentally several key capabilities for autonomous accelerator operation. We show dynamic use of validated tools in a way that would be difficult to program deterministically, making use of facility documentation for decision-making and providing accessibility via natural language.

In all three cases, the agent is not a fixed sequencer that executes a deterministic process. It reasons about which tool to use for a given step, how to set up each optimization run, and when to move from one task to the next. 
It grounds these decisions in accelerator knowledge from documentation, literature, the record of past operation, and descriptions of procedures given by expert operators. 
With these sources and tools, the agent configures, runs, and interprets the tuning and startup process.

To achieve reasoning agentic control, this work links well-validated optimization engines with an agentic framework for safety-critical control systems.  This builds on two independently matured efforts, pursued at SLAC National Accelerator Laboratory (SLAC) and Lawrence Berkeley National Laboratory (LBNL): \textbf{Xopt}~\cite{ref:xopt}, the optimization engine (with Badger~\cite{ref:badger} as its control-room interface), and \textbf{Osprey}~\cite{ref:osprey,ref:osprey-status}, an agentic framework designed to interface with accelerators and their associated suite of information systems and operator tools in a way that is compatible with modular, cross-facility deployment.

In the next section (Section~\ref{sec:arch}) we describe the modular approach / architecture used, in Section~\ref{sec:demonstrations} we describe the experimental demonstrations and results, and in Section~\ref{sec:conclusion} we discuss the results, impact, and future directions. Additional details can be found in the Appendices.

\section{Agentic Approach: A Layered Architecture}\label{sec:arch}

We approach the problem of autonomous agent-driven tuning in a modular, layered architecture: an agent (Osprey) provides reasoning capabilities. It ingests additional context (e.g., ``knowledge packs'' derived from documentation, code resources, and the scientific literature) and skill files (see Appendix~\ref{app:osprey-detail}).
It uses a common interface to link to well-validated optimization/control tools (Xopt/Badger) for accelerator startup and tuning.
This enables the agent to use the same exact tools an operator would use in the control room, complete with the facility-specific safety measures.

\begin{figure}[t]
\centering

\input{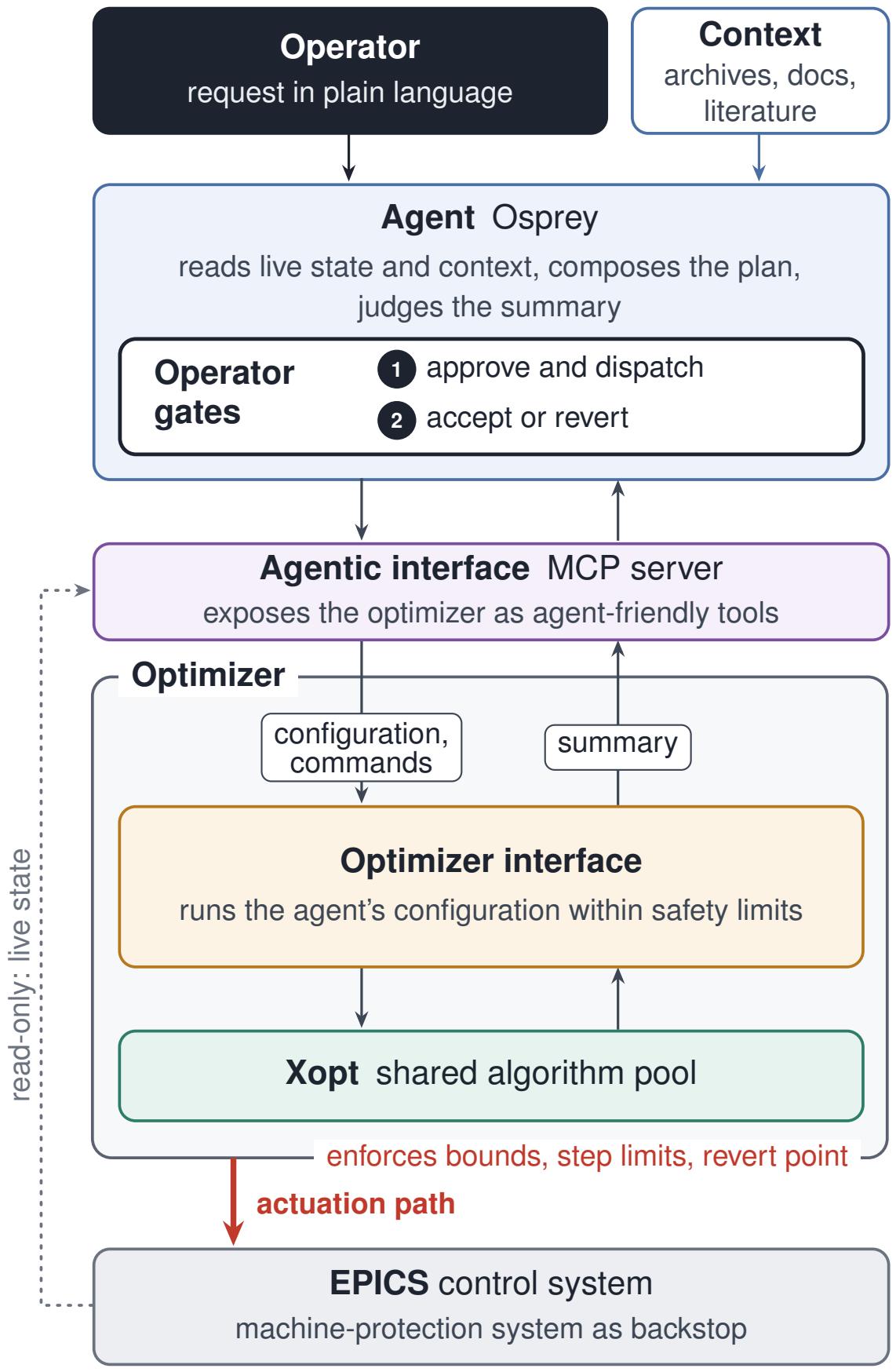}
\caption{\textbf{The joint architecture shared by all three deployments.}
The agent (Osprey) composes a plan from live machine state and additional context, and judges the summary that comes back from the run.
Between the agent and the optimizer sits an MCP server.
It gives the agent the optimizer's functions as a fixed set of tools, and each tool can only do the limited actions declared for it.
Each facility has its own optimizer interface: APEX at the ALS, Badger at LCLS, and a Python workflow runner at FACET-II (with Xopt underneath each of these for housing optimization algorithms).
The agent writes its plan in the format that the local optimizer interface reads. Before a run, the operator approves the plan, and only then is it sent to the machine.
After the run, the operator keeps the new settings or reverts the machine to its earlier state.
Live machine state reaches the agent read-only through the MCP server (dotted line), and the red arrow is the actuation path into the machine.}

\label{fig:architecture}
\end{figure}

As it stands, the linked system has three layers with a strict division of labor: Osprey reasons and plans, the optimizer interface configures runs and keeps them within safety limits, and Xopt executes the individual optimization/control runs.
Below them sits the control system, which is EPICS at all three facilities involved in these demonstrations. Fig.~\ref{fig:architecture} shows the architecture.

\subsection{Osprey: The Agentic Layer}\label{subsec:osprey}

Osprey~\cite{ref:osprey,ref:osprey-status} is an agentic framework built for safety-critical control systems, in which an LLM agent reasons over machine state, documentation, and history and acts only through bounded, capability-scoped tools.

Every agent capability is exposed as a tool with a fixed, declared set of inputs and outputs and a bounded set of actions it can take.
Individual tools are served over the Model Context Protocol (MCP)~\cite{ref:mcp}, giving a uniform interface to control-system primitives (e.g., EPICS \texttt{get}/\texttt{monitor}), reference-document retrieval, and optimization tools.
Every action (or group of actions) passes a human-in-the-loop (HITL) gate: if the operator declines, the action is not carried out.

Above these safety properties sits a process loop: the agent reads live state, documentation and past runs, composes a machine-readable plan, dispatches it through the gates below, and judges the structured summary that comes back, deciding whether to refine the plan, return the decision to the operator, or conclude. 

\subsection{The Optimizer Interface Layer}\label{subsec:apex}

The optimizer interface layer takes a machine-readable run configuration (objectives, variables, bounds, step limits, algorithm, surrogate), runs it with Xopt as the optimization engine and within the safety limits, and returns a structured summary of the results.
At the ALS this layer is APEX, LBNL's online-optimization framework~\cite{ref:apex}.
At LCLS it is Badger~\cite{ref:badger}, a control-room graphical user interface to Xopt, and at FACET-II it is a custom Python workflow runner with Xopt.

An environment plugin provides a way to interface with the live machine, a simulator, or a ``virtual accelerator.''
Every plugin implements the same fixed protocol, so the same code runs against a live machine, a simulator, or a virtual accelerator.
Each environment plugin is a separately installable software package that declares the variables and observables of one machine, simulator, or virtual accelerator.

A tuning task is encoded in a short YAML file (a task template) that selects an environment and sets the objective, the variables and their ranges, any constraints, and the algorithm with its hyperparameters.
Setting up a new task, or adapting an existing one to different conditions, is done by editing this file.
When the agent plans a run, it composes a file of this kind.

The interface layer enforces the safety limits itself.
Before any setting reaches the machine, the layer checks every proposed point against the variable ranges and the maximum step size. For example, in the FACET-II case, a YAML file specifies these limitations; in the LCLS and ALS cases, the limits come from the EPICS control system PV limits.
At the start of each run the layer also saves the initial machine state, so any run can be reverted.

\subsection{Xopt: The Optimization Engine}\label{subsec:xopt}

Xopt~\cite{ref:xopt} is a mature optimization framework: a library of optimization/control algorithms with a generic Python interface.
Adjustments to algorithms have been made to make them more suitable for online tuning in accelerator problems.
Xopt has been used across the accelerator community, and its algorithms outperform manual tuning where the problem is well posed, but posing the problem, and stringing many such problems into a startup, is left to the operator. By modularly connecting Xopt to Osprey, we are able to make good use of these previous developments. Problems are described in terms of  variables, objectives, and constraints (VOCs) and paired with an evaluate function that users can modify to connect with their system. 

In these studies, Xopt~\cite{ref:xopt} supplies the algorithms that the agent orchestrates.
It currently includes, for example, Bayesian optimization with upper-confidence-bound or expected-improvement acquisition, multi-objective Bayesian optimization, Bayesian exploration (information-based sampling), model-free descent (RCDS, Nelder-Mead), extremum seeking, evolutionary multi-objective search (CNSGA), and space-filling samplers for seeding. The agent is allowed to adjust the standard Xopt run specifications to select algorithms, hyperparameters, controllable machine settings, controllable machine setting ranges, and objectives.

\subsection{Safety Across the Layers}\label{subsec:safety}

The agent is constrained at the tool boundary (capability scope, human-in-the-loop gates), the interface layer constrains every proposal it forwards (bounds, step limits, revert points), and the machine-protection system remains the backstop beneath both.
The agent never writes to the control system directly; actuation happens only inside the bounded optimizer run.
Because the machine state is saved at run start, the operator can restore it at run termination, so any change the run makes is retained only if the operator explicitly accepts the final setpoint rather than reverting.

The operator's approval of the composed plan is required to dispatch it.
After the run, the operator accepts or reverts the result.
Everything in between is handled by the agent: it assesses the machine, composes the plan, watches the run, and judges the outcome.
FACET-II extends autonomy between its six phases without removing a gate, by letting one approval cover more steps.
Other facilities can use the same approach to match the system to the level of trust that their operations culture supports.

\section{Experimental Demonstrations}\label{sec:demonstrations}

As described in Section~\ref{sec:intro}, we experimentally demonstrate several novel capabilities in autonomous accelerator tuning enabled by agentic AI, and we do so across three facilities: LCLS, FACET-II, and ALS. In Section~\ref{subsec:lcls1}, we report results at LCLS where an agent configured optimization/control routines from natural language commands, conducted hyperparameter tuning for optimization/control algorithms that were previously too complicated to use routinely in operation, and conducted a sequential tuning campaign for high-dimensional FEL tuning across the LCLS linac. In Section~\ref{subsec:facet}, we describe results from FACET-II, where an agent orchestrated and supervised a multi-step startup process involving several distinct individual setup tasks for the injector. In Section~\ref{subsec:als}, we describe results from ALS where an agent monitored machine performance, decided whether intervention was needed, and created and executed tuning plans from live machine state analysis. In all cases, we use the architecture described in Section~\ref{sec:arch}. To our knowledge, these are the first experimental demonstrations using AI agents for complex tuning task orchestration in accelerators.

\subsection{LCLS: Complex FEL Facility Tuning from a Natural-Language Command}\label{subsec:lcls1}

The LCLS~\cite{ref:lcls} is a $\sim$3-km-long free-electron laser (FEL) user facility. Each experiment needs a different photon beam, requiring daily re-tuning of the entire accelerator. In addition to standard operating modes, LCLS is also at the forefront of development for novel operating modes, which often require very different tuning setups and sometimes additional equipment. Tuning up the FEL for user delivery is a challenging task with hundreds of variables that need to be routinely adjusted by operators. In addition, there is substantial pressure to deliver high-quality beam to users with minimal tune-up time.  

\begin{figure*}[b]
\centering
\input{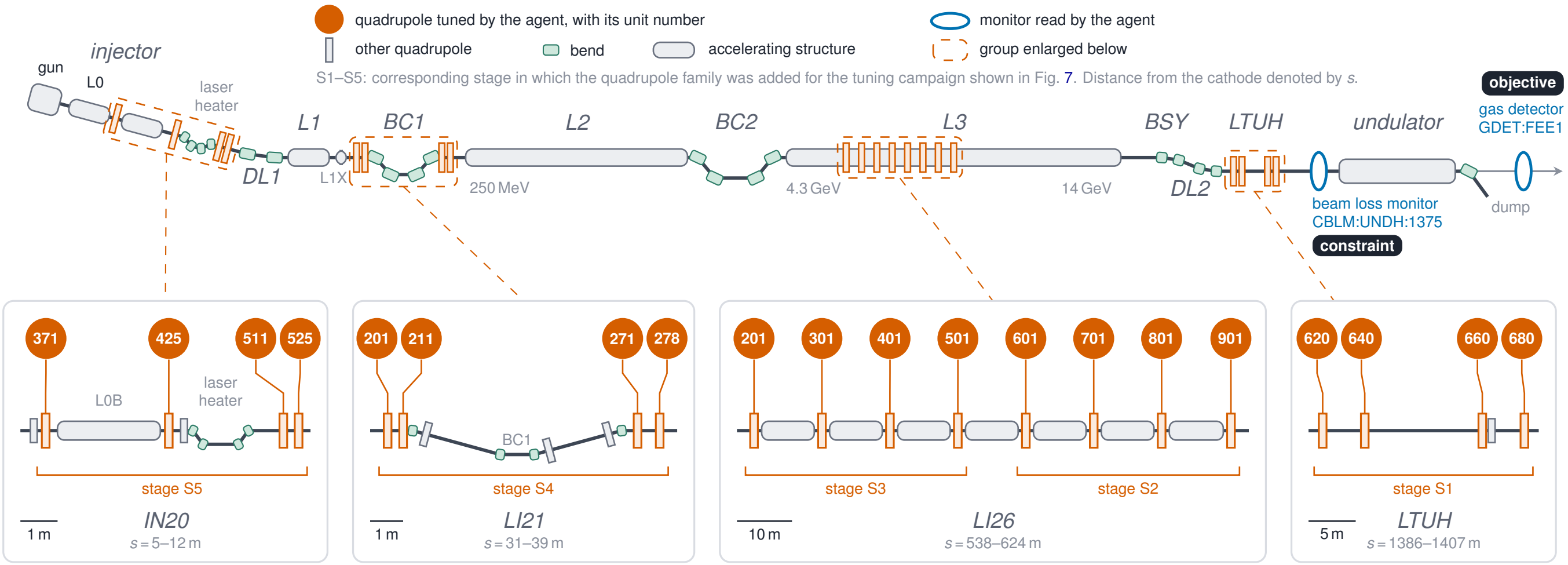}
\caption{Layout of the normal-conducting linac of the LCLS FEL facility at SLAC. Note we are not showing the two new undulator lines and the superconducting linac. In this study we control the IN20, LI21, LI26, and LTUH quadrupole families (20 variables total which span from the injector to the undulator entrance), measure the beam losses on beam loss monitors, and measure the FEL pulse intensity on a gas detector after the undulator.}
\label{fig:lcls-layout}
\end{figure*}

The Badger interface~\cite{ref:badger} and the Xopt optimization library~\cite{ref:xopt} have been available in the control room for several years. However, a major barrier to their day-to-day use is that the setup of each optimization run has a time and cognitive overhead cost. A user needs to navigate the interface to set up the optimization run. This includes setting the variables to use, their search ranges, the objective function formulation to optimize, the output constraints, the algorithm choice, and algorithm hyperparameters (Appendix~\ref{app:osprey-detail}). 

Even seemingly simple components of this setup can be more challenging than it first appears. For example, selecting the FEL pulse intensity on the gas detector diagnostic as an objective requires additionally choosing a measurement duration and a statistical percentile over the acquired \qty{120}{\hertz} readings, both of which will impact optimizer performance. 
The learned output constraints can include, for example, a list or sum of beam loss monitor readings, or a minimum FEL pulse intensity to avoid transgressing, etc. The setting ranges that are sensible to use in tuning also vary depending on the particular beam configuration. And finally, because each beam configuration is different and the machine is changing over time, different optimization configurations and hyperparameters are required even for nominally the same high-level task. Setting this up quickly under time pressure for beam delivery is challenging even for an expert. 

We demonstrate experimentally three ways an agent can assist in automated FEL pulse intensity tuning: simplifying optimization run setup based on available tuning tools, automating algorithm hyperparameter tuning, and orchestrating small-to-large scale tuning campaigns spanning the entire accelerator. These are described in the sections below.

For all of these, we chose one of the most common tuning tasks in the control room as the target: the FEL pulse intensity is the output to optimize, the quadrupoles throughout the machine can be used as controllable variables, and the beam loss is a learned output constraint (i.e., the algorithm must keep the beam loss below some acceptable threshold).  Figure~\ref{fig:lcls-layout} shows a representative diagram. In all cases, Osprey had visibility into the historical Badger runs on the real machine, documentation on Badger and Xopt, and additional information about algorithms (e.g., publications) distilled into a small ``knowledge pack'' and set of skills (see Appendix~\ref{app:osprey-detail} for more information). We also gave Osprey expert operator instructions to provide guidance on how to handle cases not directly included in any of the aforementioned information sources (e.g., how to set up beam loss constraints). The objective used throughout is the 80th percentile of the gas-detector pulse energy over the last 120 shots, which corresponds to one second at the \qty{120}{\hertz} repetition rate. 

\begin{figure*}[t]
\centering
\input{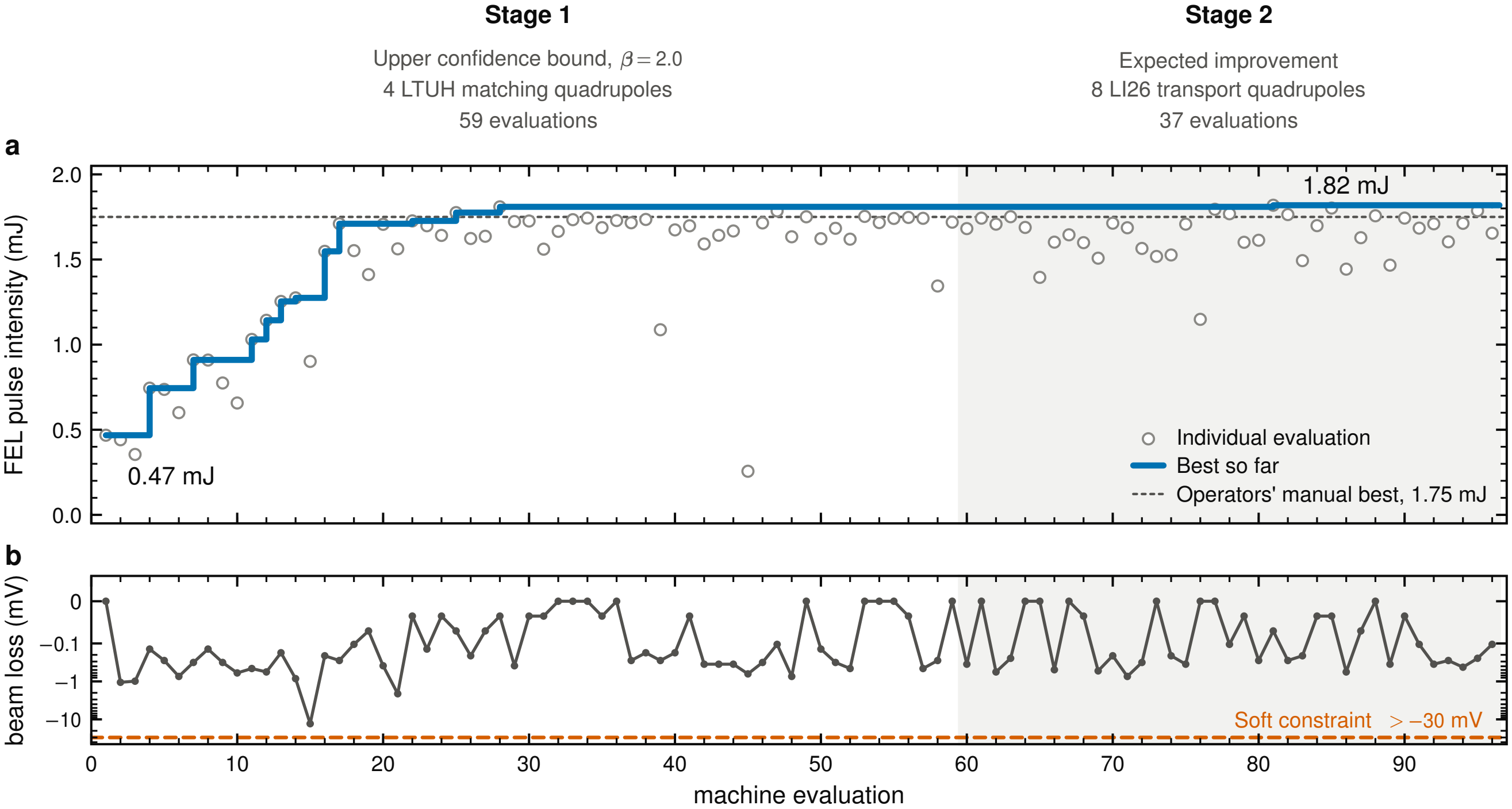}
\caption{\textbf{Experimental FEL tune-up from a natural language command, historical runs, and operations expert input.} Representative run for agent-driven tuning of the LCLS pulse intensity using the quadrupoles, spanning approximately 20 minutes.  Data is from 26 June 2026. 
\textbf{a},~Pulse intensity for each evaluation (points) and the best value so far (line), in the two optimization stages that the agent composed and ran. Note that the agent adjusted the algorithm used automatically when increasing to a higher number of quadrupole variables in the second stage, based on analysis of the past performance / Badger run archive at LCLS. The dotted line is the best value of a manual sweep by the operators earlier in the same shift. 
\textbf{b},~The undulator beam-loss monitor, which was used as a soft learned output constraint. The axis is linear within \qty{0.1}{\milli\volt} of zero and logarithmic below that. Also note this run shown was for a different day and configuration than the other LCLS studies in the other figures, hence the higher achieved FEL pulse intensity. }
\label{fig:lcls-autotune}
\end{figure*}

\begin{figure*}[t]
\centering
\input{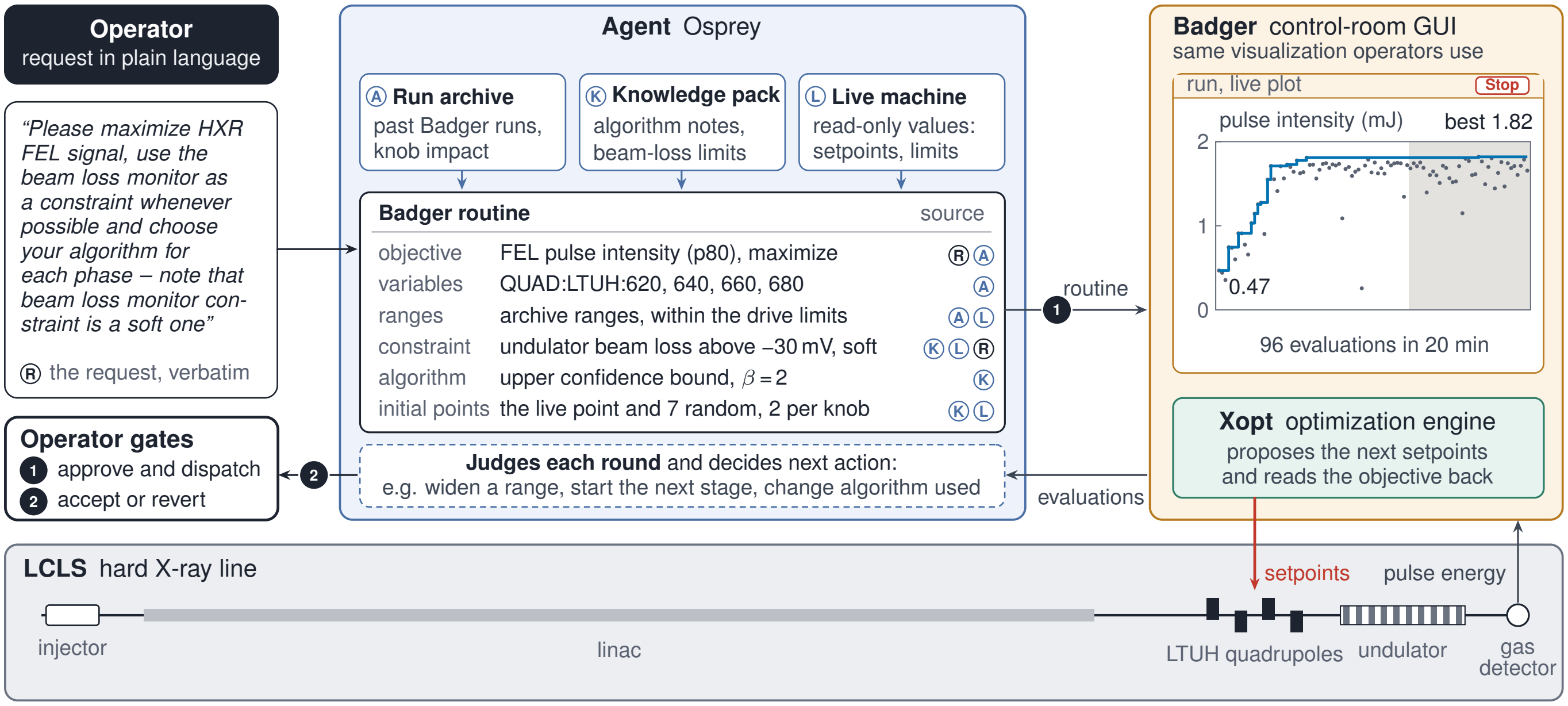}
\caption{\textbf{From a request in plain language to FEL tuning at LCLS.} The operator states the goal in a sentence. The
agent grounds every field of a Badger routine in a source: the run archive (A), its knowledge pack (K), read-only live readings
of the machine (L), or the request itself (R). After the operator approves it (gate 1), the routine runs in the same Badger
window that operators use, and only Badger writes to the machine. The agent judges each
round from the evaluations that come back, and proposes the next round or stage or reports the best point, which the operator
accepts or reverts (gate 2).}
\label{fig:lcls-agent-concept}
\end{figure*}

\begin{figure*}[t]
\centering

\input{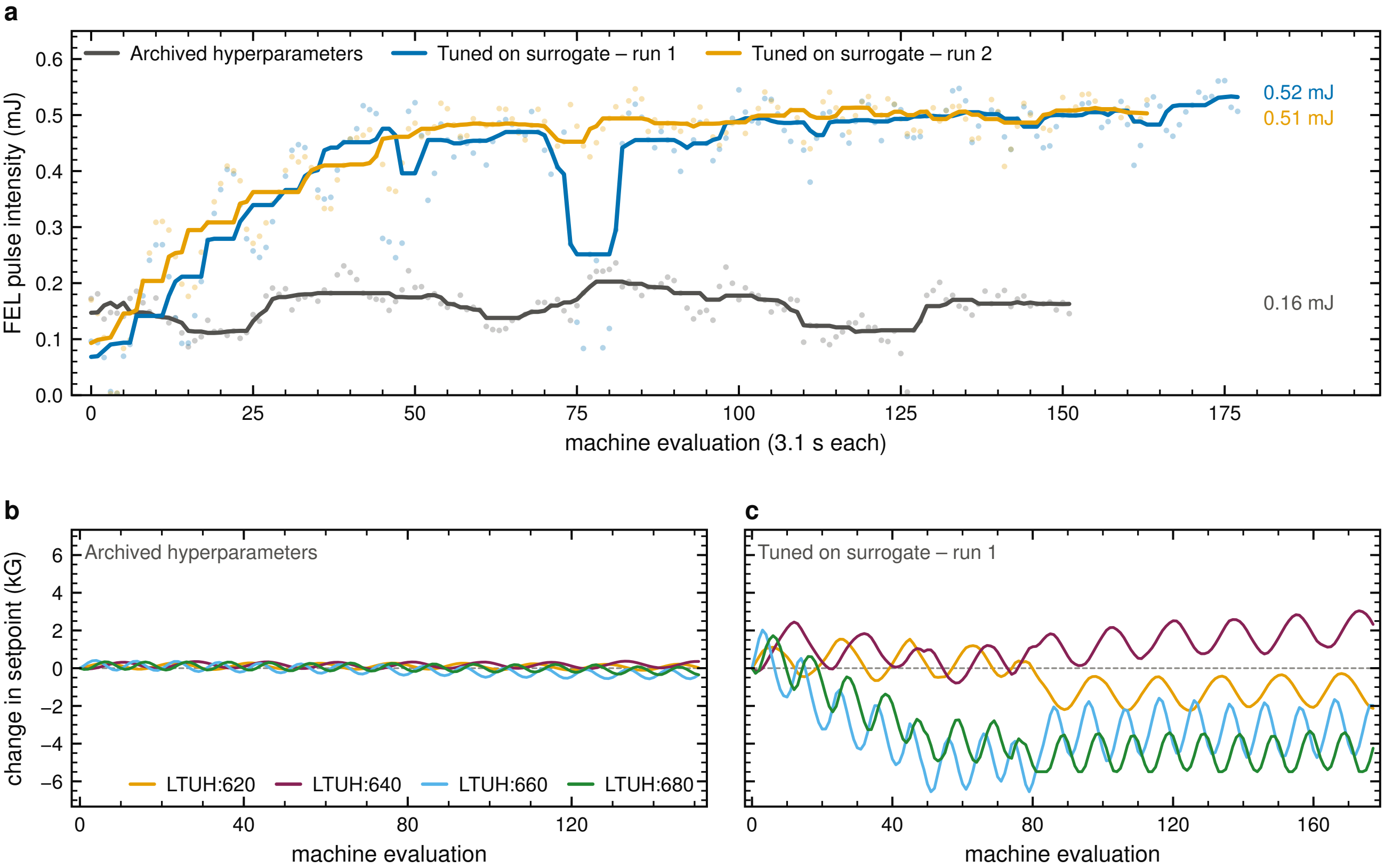}
\caption{\textbf{Experimental LCLS tuning with algorithm hyperparameters that the agent refined on a surrogate model.} \textbf{a},~All three experimental runs use ES to act on the four LTUH matching quadrupoles and maximize the FEL pulse intensity: tuning with previously optimal hyperparameters from the run archive (dark grey), tuning with hyperparameters that the agent found on a surrogate model of the FEL (blue, run~1), and a repeat with the agent-tuned hyperparameters in a new Badger session (orange, run~2). Measured pulse intensity is shown for each evaluation (points) and the rolling median for an 11-point window (lines). The labels at the right give the median of the last ten evaluations of each run, in the color of the run.  Data is from 25 September 2026. 
\textbf{b},~Setpoint movements of each quadrupole relative to the first evaluation of the run, with the archived hyperparameters, and \textbf{c},~with the agent-tuned hyperparameters.}
\label{fig:lcls-es-sim}
\end{figure*}

\begin{figure*}[t]
\centering
\input{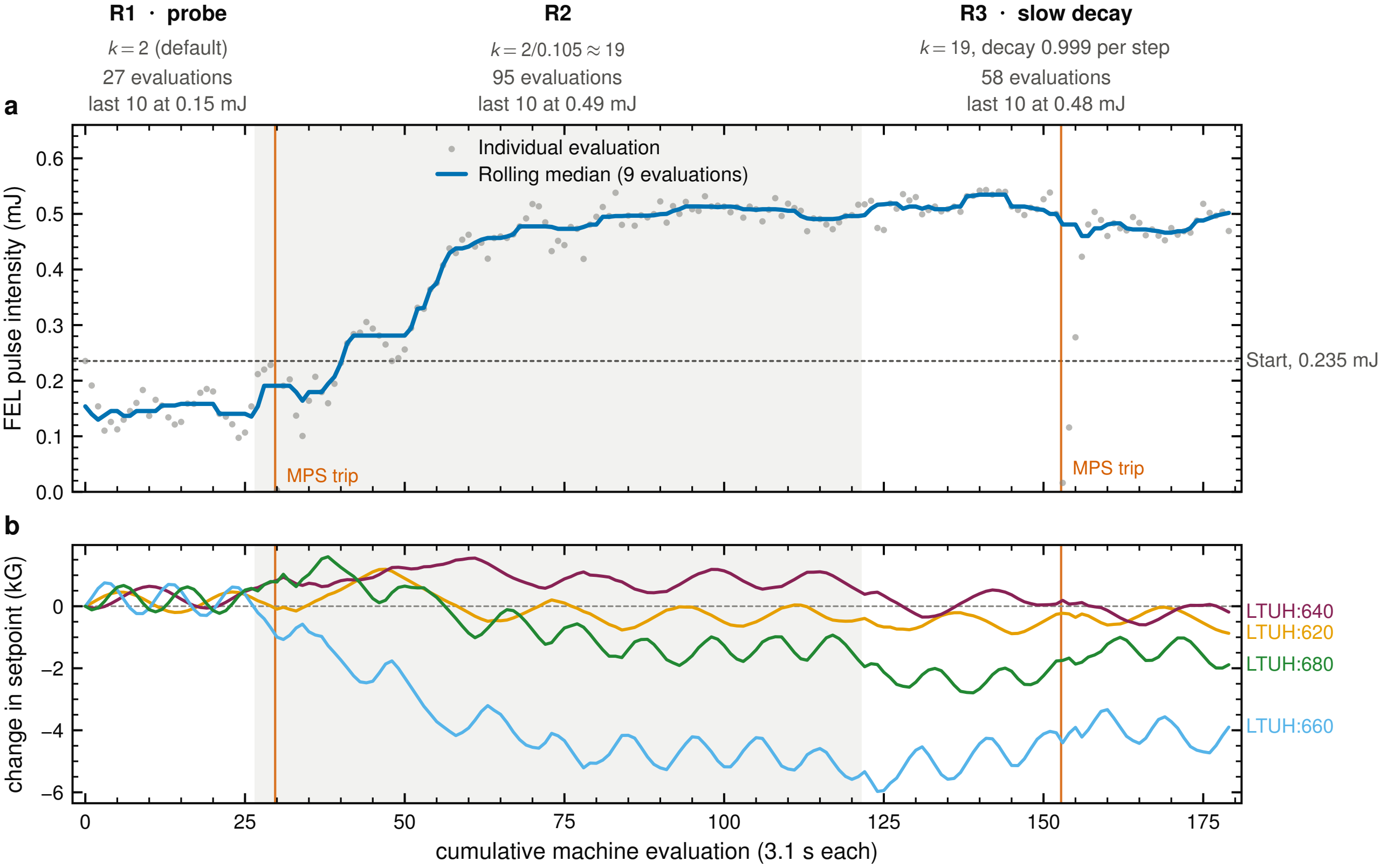}
\caption{\textbf{Experimental LCLS tuning with algorithm hyperparameters  that the agent refined on the machine.}
The agent ran three successive Badger/Xopt runs (R1--R3) with ES on the four LTUH matching quadrupoles: R1 is a probe to assess the default hyperparameters, R2 uses an improved set of hyperparameters chosen by the agent according to the rule of thumb it established (see Appendix~\ref{app:lcls-es}), and R3 is a follow-up refinement that adds a slow decay of the ES dither amplitude. Each run started from the machine state obtained during the previous run. Note there were also two machine protection system (MPS) faults recorded lasting \qty{1}{\second} each. These show up as a low FEL pulse intensity reading (a dropout). After each dropout the agent read the gas detector again and continued the run once signal was restored.  Data is from 25 September 2026. 
\textbf{a},~Pulse intensity for each evaluation (points) and a rolling median (line).
Above each run we show the gain, the number of evaluations, and the median of the last ten evaluations. The vertical lines mark two unrelated trips of the machine protection system (MPS).
\textbf{b},~Setpoint of each quadrupole relative to the start of R1. }
\label{fig:lcls-es-machine}
\end{figure*}

\subsubsection{LCLS: Algorithm Setup from Historical Runs and a Natural Language Command}\label{subsec:lcls2}

We enabled Osprey to examine the current machine state from live readings, leverage information from the Badger/Xopt documentation and code bases, and read the entire Badger/Xopt optimization run history on LCLS. Osprey was then able to set up appropriate Badger/Xopt optimization runs from a natural language command, for example ``tune up the FEL pulse intensity using the most commonly used quadrupoles, informed by the best performing run configurations from the Badger archive.''  

In tests the agent was able to create an Xopt run routine that a user could then inspect and approve, and then it could execute the routine on the live machine through Badger. By running with Badger, an operator has the same live plotting they would use during a manually launched Badger run, as well as the ability to take over via the typical user interface at any time, including stopping a run. 

In some cases, there is important information for a new run that is not well represented in the Badger run archive. For example, previous runs did not often include the variables for the beam loss monitors, and associated constraints on the maximum allowable beam losses. To augment this, we included written expert operations input on what variables and acceptable beam loss measurement values to use. The agent was then able to incorporate beam loss as a learned output constraint in the optimization routine \cite{ref:xopt-bo}.

A representative experimental run is shown in Fig.~\ref{fig:lcls-autotune}, where the agent chose the algorithm, the algorithm hyperparameters, the set of quadrupoles (based on historical runs), the constraint setup, and the objective function setup. From a de-tuned condition, the run raised the FEL pulse intensity from \qty{0.47}{\milli\joule} to \qty{1.82}{\milli\joule}, which was comparable to the hand-tuned value of \qty{1.75}{\milli\joule}.  (Note: this study was run on a different day and FEL configuration than the other LCLS studies reported here later, hence the higher achieved FEL pulse intensity for this case vs. the others). 

The operator asked the agent to choose the algorithm of each stage, and the agent reported its reasoning. For the first stage, it chose the LTUH quads (the four quadrupoles with the largest historical effect based on the run history). Since it is a small number of quads, the agent chose BO with upper confidence bound as the acquisition function, to explore the noisy response before it converged. For the second stage, which used four additional quadrupoles, it chose BO with expected improvement as the acquisition function, which historically has worked better for refining the solution around an already good working point. 

The time from the request to the last evaluation was approximately 20 minutes: 3 minutes for the agent to compose the first routine, and then 10 and 6 minutes for the two optimization stages. Within that, it took approximately 3 minutes for the first optimization stage to reach the optimum. This is a reasonable amount of time for use in routine tuning (3 minutes for composition, 3 minutes to reach an optimum). 

\subsubsection{LCLS: Automated Hyperparameter Tuning, and Hyperparameter Tuning Strategy Synthesis}\label{subsec:lcls3}

In some cases, an algorithm is well-suited for particular use cases in routine accelerator tuning, but the hyperparameters are too challenging to re-tune on the fly to obtain reliable performance (in terms of tuning speed and solution quality). An example of this for LCLS is extremum seeking (ES)~\cite{ref:scheinker-es2013, ref:scheinker-es}. ES is a local feedback control algorithm that is well-suited for fine-tuning in many dimensions, making it especially appealing for drift compensation and fine-tuning for large facilities \cite{PhysRevAccelBeams.22.082802}. Previous work has also linked broader system models for obtaining coarse solutions and  local feedback for fine-tuning, including preliminary demonstrations in simulation and in experiment at LCLS \cite{demo_model_indp_control, aedsurro1, EdelenNeurIPS2017}.  

However, because of the challenge of hyperparameter tuning and the need to constantly update hyperparameters due to changing beam operating modes, ES has not yet been used in routine operation at LCLS, despite a strong desire to do so and prior exploratory tuning demonstrations. This includes some demonstrations from nearly a decade ago \cite{demo_model_indp_control}, which further highlights the challenge of the hyperparameter tuning issue. 

ES applies a small oscillation (dither) to each variable at a different frequency, and it uses the response of the objective to move the knobs toward an optimum, roughly approximating gradient descent. Its performance depends strongly on  hyperparameters. In the Xopt implementation, the exposed hyperparameters are the feedback gain~$k$, the amplitude of the dither ES places on controlled variables~$s$, and the size of the search box (variable/setting range). Good values depend on the problem at hand and on the noise in the measurement. The optimal values change both when the operating mode of the machine changes and due to drift over time for the same operating mode. 

In our tests, we show that the agent can quickly find optimal hyperparameters, in two different ways: (1) leveraging a virtual accelerator (VA) model of LCLS to test hyperparameters and/or (2) directly assessing and updating hyperparameters on the machine based on sequential ES runs. It chooses hyperparameters based on observations of the VA and/or real system and guidelines synthesized from the literature. In our case, the VA is a simple ML surrogate model trained on several years of archived data from LCLS to predict the FEL pulse intensity (for example, see earlier iterations in \cite{Gupta2021ReliableUQ}).

To help accomplish this, the agent was given a condensed ES tuning knowledge pack (i.e., a written file with guidelines / information on ES). We first used a separate session in Claude Code with Opus 5 to ingest the Xopt ES implementation (previously contributed by Alexander Scheinker from LANL) alongside a variety of published papers on ES describing how it works and some hyperparameter tuning guidelines. This was then condensed into the knowledge pack. Interestingly, Claude appears to have synthesized a new analytic rule of thumb for ES hyperparameter tuning given the Xopt implementation, which it then tested out on the LCLS FEL surrogate model to verify the approach. It allows the agent to look at the response of the objective from a trial ES run, derive a computed value from it characterizing the effectiveness of the control loop, and from this compute an updated gain hyperparameter that is expected to perform better. More details on this are given in Appendix~\ref{app:lcls-es}. A brief manual (i.e., 100 percent human) and AI-assisted inspection of the relevant papers and additional resources did not show the same hyperparameter tuning formula, though it is intuitively consistent with descriptions of how ES works. It performs better than some of the previous guidelines on hyperparameter choices from \cite{ref:scheinker-es2013}; using guidelines from Section IIIB in \cite{ref:scheinker-es2013} would have yielded k approximately 100$\times$ less than the optimal values found here. We plan to follow up further with ES experts on this interesting topic.

In the first approach, the agent tuned the ES hyperparameters on the surrogate model of the FEL (see Appendix~\ref{app:lcls-es}) before applying them to the machine. The agent then applied the resulting algorithm on LCLS in Badger/Xopt, tuning the four quadrupoles of the LTUH line. We also ran a comparison using hyperparameter values from the archive of previous runs, which were quite laboriously hand-tuned to provide optimal performance during a dedicated machine development beam shift. As can be observed in Fig.~\ref{fig:lcls-es-sim}, those archived hyperparameters no longer performed well for FEL pulse intensity tuning with the current state of the machine.

The overall results are shown in Fig.~\ref{fig:lcls-es-sim}, where both the quadrupole movements and the resulting improvement in FEL pulse intensity show the positive impact of ES with the agent-tuned hyperparameters. In the original ES run with historical hyperparameters, the quadrupoles moved at most \qty{1.0}{\kilo\gauss}, and the pulse intensity stayed near \qty{0.16}{\milli\joule}. With the agent-tuned hyperparameter values, the quadrupoles moved substantially more, and the pulse intensity rose to \qty{0.52}{\milli\joule}, three times higher. A repeat run with the same agent-tuned values, in a new Badger/Xopt session, reached \qty{0.51}{\milli\joule}. Each of these values is the median of the last ten evaluations of the run. The main issue with the archived hyperparameters was that the dither was several times too small relative to the shot-to-shot noise.

To address cases where a machine model may not be available, we also tested a second approach where the agent tuned the hyperparameters directly on the machine in successive runs (Fig.~\ref{fig:lcls-es-machine}). Osprey first ran a short probe with the default gain $k = 2$, examined the resulting FEL pulse intensity behavior over the probe, and adjusted the $k$ value. See Appendix~\ref{app:lcls-es} for more details. 

This approach also shows improvement in the pulse intensity and tuning speed relative to the original hyperparameters, with performance similar to tuning on the surrogate (albeit with a longer total execution time to reach optimal pulse intensity than the surrogate-tuned case due to the 27 initial evaluations probing the machine directly). From \qty{0.24}{\milli\joule} at the start, the pulse intensity was \qty{0.15}{\milli\joule} at the end of the probe and \qty{0.49}{\milli\joule} at the end of the next run.  Two machine-protection (MPS) trips, unrelated to the study, briefly stopped the beam to the undulator during the runs (Fig.~\ref{fig:lcls-es-machine}a). 

\subsubsection{LCLS: High-Dimensional Tuning Campaigns}\label{subsec:lcls4}

\begin{figure*}[t]
\centering
\input{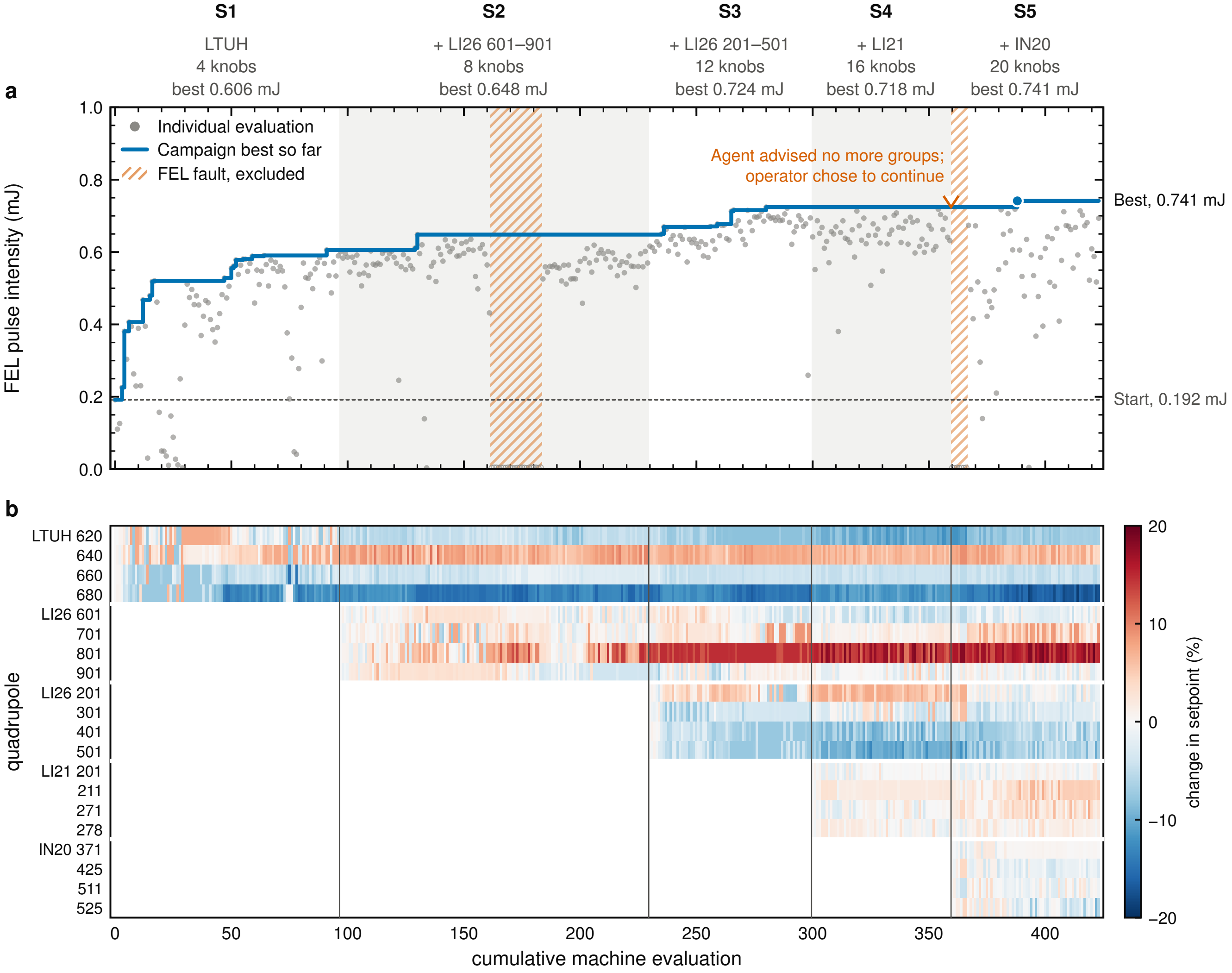}
\caption{\textbf{A downstream-to-upstream tuning campaign on the LCLS hard X-ray line, spanning the injector quads up to the entrance of the undulator.}
Each stage (S1--S5) adds the next quadrupole group upstream and keeps all the groups tuned before it (4 to 20 quads).  Data is from 25 September 2026. 
\textbf{a},~Pulse intensity for each evaluation (points) and the best value of the campaign so far (line). The cross-hatched bands denote two rounds that FEL faults interrupted (unrelated to our tuning).
The v marker denotes where the agent recommended that the campaign add no more groups and the operator chose to continue the campaign.
\textbf{b},~Change of each quadrupole setpoint from its value before the campaign, as a percentage of that value. A blank cell means that the quadrupole was not yet in the search. The \% change is calculated as (final $-$ initial)/initial.}
\label{fig:lcls-campaign}
\end{figure*}

LCLS has many quadrupoles that can be adjusted to impact the FEL pulse intensity, but a direct optimization/search over all of them at once is difficult due to the dimensionality and sensitivity of the FEL pulse intensity and beam orbit to changes. There are upward of 100 quadrupole magnets, with only a subset of these being used regularly. If the magnets are tuned too aggressively, the beam is easily lost and the machine will trip off, interrupting operations. The more magnets that are tuned in tandem, the greater the likelihood of any one step resulting in a beam loss that trips the machine protection system off.

As a result, accelerator pulse intensity tuning with  quadrupoles at LCLS is often split into smaller sub-problems grouped by quadrupole ``family'' (i.e., grouping by location in the machine). Operators will start with tuning the injector quads and move downstream family-by-family to the quads directly in front of the undulator, or vice versa. 
However, this iterative process is time-consuming and leaves performance on the table because the full flexibility of the quads being tuned in tandem is not being leveraged.

Other approaches can tune more quadrupoles simultaneously. For example, output-constrained and trust-region-based approaches such as trust region Bayesian optimization (e.g., TuRBO) \cite{ref:xopt-bo} can carefully navigate the search space while learning to avoid constraint violations. Other approaches leverage expected physics-informed correlations between quadrupoles to narrow the search space \cite{ref:duris-bo}.  However, these approaches have the same hyperparameter and optimization configuration challenges that were described earlier.

Here, we demonstrate the ability of an agent to run a high-dimensional tuning campaign on the different quadrupole tuning families at LCLS, spanning the injector through the entrance to the undulator. Alongside the algorithm, optimization variables and ranges, and hyperparameter choices, the agent had to reason about when it made sense to continue the campaign and add additional quadrupole families, or to stop the campaign. It also had a total fixed time budget for the campaign, as the speed of beam delivery is important to consider at LCLS. 

In this demonstration, the agent ran a campaign that started with the undulator quads and moved upstream (Fig.~\ref{fig:lcls-campaign}).
The first stage tuned the four matching quadrupoles in front of the undulator (the LTUH quads), and each later stage added the next adjacent quadrupole group upstream. A major distinction between this and the typical operations approach is that all the quadrupole groups are tuned together as they are accumulated, vs. being tuned independently. The number of adjusted variables thus grew from 4 to 8, 12, 16 and 20. Bayesian optimization is used throughout~\cite{ref:xopt-bo}. Due to the increasing sensitivity of the FEL pulse intensity to movements of the greater number of quads, in the later stages the agent added a TuRBO trust region~\cite{ref:turbo}. The trust region expands and contracts the allowed setting ranges depending on whether constraints are violated or close to being violated (e.g., beam losses, lower limit on FEL pulse intensity), and re-centers on the most recent optimal point. At the end of each stage, the agent compared the best value of the stage with the best value of the stages before it to help decide strategy for the subsequent run.

Through the campaign, the best pulse intensity rose from \qty{0.19}{\milli\joule} to \qty{0.74}{\milli\joule}, a factor of 3.9. The campaign lasted around 20 minutes, well within an acceptable time for tuning in the control room. 
FEL faults that were unrelated to our control actions interrupted two rounds. Most of the FEL improvement came in the first stage, from tuning magnets near the  undulator. The later stages further improved the performance gain.
Table~\ref{tab:lcls-quads} gives the setpoint of each quadrupole before the campaign and at its best evaluation. The largest changes, up to \qty{17}{\percent}, are in the LTUH and LI26 groups near the undulator; quadrupoles in LI21 or the injector changed by less than \qty{5}{\percent}.

The campaign shows that the agent can extend a search, step by step, to encompass the whole set of machine quadrupoles, and decide when it may not be useful to continue.  After Stage~4, the search over 16 quadrupoles had not improved on the 12 quadrupoles of Stage~3. The agent therefore recommended that the campaign add no more quadrupole groups. It proposed to spend the remaining evaluation budget on the twelve quadrupoles of Stage~3, and it gave the operator three alternatives: run Stage~5 as planned, test the injector group alone, or stop the campaign. The operator overrode the recommendation and selected Stage~5 as planned, because we wanted to test full-scale tuning with all the quadrupoles. The agent then ran Stage~5 with all twenty quadrupoles, and the FEL reached \qty{0.74}{\milli\joule} (Fig.~\ref{fig:lcls-campaign}a). 

This result also highlights the performance improvement gained by tuning all of the quadrupoles together vs. only one quadrupole family (e.g., the LTUH quads, which are the most common ones that get tuned by hand). The ES study and the high-dimensional tuning campaign were run on the same day for the same machine configuration, back to back. ES on the 4 LTUH quads was able to achieve \qty{0.52}{\milli\joule} pulse intensity, the S1 stage using BO with the LTUH quads was able to achieve \qty{0.61}{\milli\joule} pulse intensity, and the full campaign with the injector through undulator quads achieved \qty{0.74}{\milli\joule} pulse intensity. Future work can systematically examine tuning all the quads simultaneously vs. sequentially treating each family individually.

\begin{table}[h!t]
\caption{\textbf{Quadrupole setpoints before the down\-stream-to-up\-stream FEL tuning campaign and at its best evaluation.}
Initial: a live reading of the machine just before the first stage. Final: the setpoint at the evaluation with the highest pulse intensity.
Setpoints are integrated field strengths. Change: (final $-$ initial)/$|$initial$|$, in percent.}
\label{tab:lcls-quads}
\footnotesize
\setlength{\tabcolsep}{4pt}

\begin{tabular}{@{}llrrr@{}}
\toprule
  {Stage} &   {Quadrupole} &   {Initial (\unit{\kilo\gauss})} &   {Final (\unit{\kilo\gauss})} &   {Change (\unit{\percent})} \\
\midrule
  {S1} &   {LTUH\,620} &   {$-43.65$} &   {$-46.56$} &   {$-6.7$} \\
 &   {LTUH\,640} &   {$46.14$} &   {$49.13$} &   {$+6.5$} \\
 &   {LTUH\,660} &   {$-65.52$} &   {$-68.43$} &   {$-4.4$} \\
 &   {LTUH\,680} &   {$54.89$} &   {$45.49$} &   {$-17.1$} \\
\addlinespace[2pt]
  {S2} &   {LI26\,601} &   {$10.40$} &   {$10.28$} &   {$-1.1$} \\
 &   {LI26\,701} &   {$-10.19$} &   {$-9.60$} &   {$+5.8$} \\
 &   {LI26\,801} &   {$10.80$} &   {$12.52$} &   {$+16.0$} \\
 &   {LI26\,901} &   {$-12.11$} &   {$-12.21$} &   {$-0.8$} \\
\addlinespace[2pt]
  {S3} &   {LI26\,201} &   {$10.45$} &   {$10.27$} &   {$-1.7$} \\
 &   {LI26\,301} &   {$-9.66$} &   {$-9.86$} &   {$-2.1$} \\
 &   {LI26\,401} &   {$12.39$} &   {$11.79$} &   {$-4.8$} \\
 &   {LI26\,501} &   {$-11.17$} &   {$-11.82$} &   {$-5.8$} \\
\addlinespace[2pt]
  {S4} &   {LI21\,201} &   {$-6.83$} &   {$-6.84$} &   {$-0.2$} \\
 &   {LI21\,211} &   {$6.54$} &   {$6.84$} &   {$+4.5$} \\
 &   {LI21\,271} &   {$-6.48$} &   {$-6.25$} &   {$+3.6$} \\
 &   {LI21\,278} &   {$8.13$} &   {$8.26$} &   {$+1.6$} \\
\addlinespace[2pt]
  {S5} &   {IN20\,371} &   {$2.92$} &   {$2.92$} &   {$+0.3$} \\
 &   {IN20\,425} &   {$-2.49$} &   {$-2.51$} &   {$-1.0$} \\
 &   {IN20\,511} &   {$3.83$} &   {$3.83$} &   {$-0.1$} \\
 &   {IN20\,525} &   {$-2.56$} &   {$-2.67$} &   {$-4.2$} \\
\midrule
\multicolumn{2}{@{}l}{  {FEL pulse intensity (\unit{\milli\joule})}} &   {$0.192$} &   {$0.741$} &   {\qty[retain-explicit-plus]{+287}{\percent}} \\
\bottomrule
\end{tabular}
\end{table}

\subsection{FACET-II: Automated Injector Startup}\label{subsec:facet}

For most electron linacs, starting and tuning up the injector for optimal beam delivery is one of the more complicated, time-consuming processes in operation. The lower-energy beams have stronger nonlinear effects, and tasks such as emittance optimization are slow by nature (see \cite{ayoub2024multipoint} for further discussion). 

\begin{figure*}[t]
\centering
\input{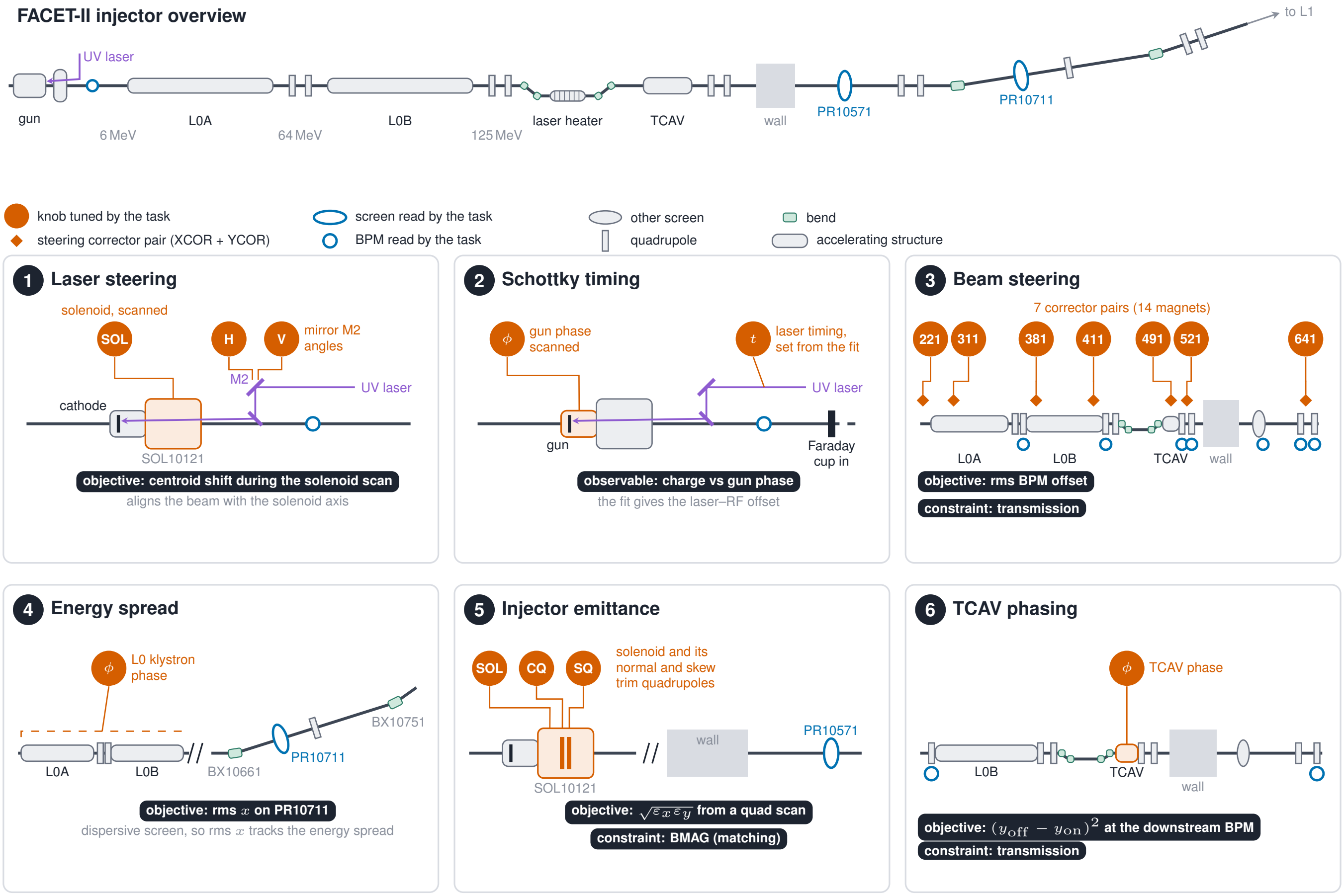}
\caption{FACET-II layout (top) and inset for each of the 6 tasks involved in injector startup that were automated with flexible Xopt routines. The agent was able to decide when to move between tasks and how to adjust key components of each task (e.g., setting ranges, algorithm hyperparameters, constraint settings) to accomplish autonomous startup of the injector.}
\label{fig:facet2-layout}
\end{figure*}

Injector startup / tune-up for FACET-II involves a sequence of six tasks: laser steering to align the photoinjector laser with the magnetic center of the photoinjector solenoid, Schottky timing adjustment for the laser and RF cavity synchronization, beam steering to ensure the beam trajectory is within the required offset limits, beam energy-spread minimization, injector emittance minimization, and transverse deflecting cavity phasing (see Table~\ref{tab:facet-phases} and Fig.~\ref{fig:facet2-layout}). These tasks are often the same or similar across different electron photoinjectors (e.g., AWA and LCLS). Ref.~\cite{ref:facet2} provides an overview of FACET-II, and Fig.~\ref{fig:facet2-layout} shows a diagram of the injector. More details on what each startup task entails is given in Appendix~\ref{app:facet}.

In the FACET-II study we demonstrated that an agent can combine a variety of tools in tandem for different sub-tasks to achieve a complete automated startup of the injector, including under beam-charge configuration changes. Charge changes require more extensive re-tuning of the injector to restore optimal performance than simply refining an existing charge working point.  Each task in injector tuning was automated as a separate Xopt routine leveraging appropriate algorithms for each case. Some of these are previously developed optimization routines (e.g., emittance minimization) that leverage ML techniques such as Bayesian optimization and BAX \cite{ayoub2024multipoint}, alongside automated adaptive measurement routines \cite{instruments7030029}. Others are feedback control tasks run in an episodic fashion, such as beam steering leveraging extremum seeking (ES). More detail on how we addressed automation of each task is given in Appendix~\ref{app:facet}.

For each task the agent checks the state of the machine, writes the task into a machine-readable configuration file (setting variable ranges, hyperparameter settings, etc., for the individual task), and submits the list to the Xopt runner. It then reads and evaluates the output log from Xopt and decides whether to continue the task, repeat the task, move on to the next task, or stop and request input from the operator (see Appendices~\ref{app:osprey-detail} and~\ref{app:facet} for more detail).

\begin{figure*}[h!t]
\centering
\includegraphics[width=\linewidth]{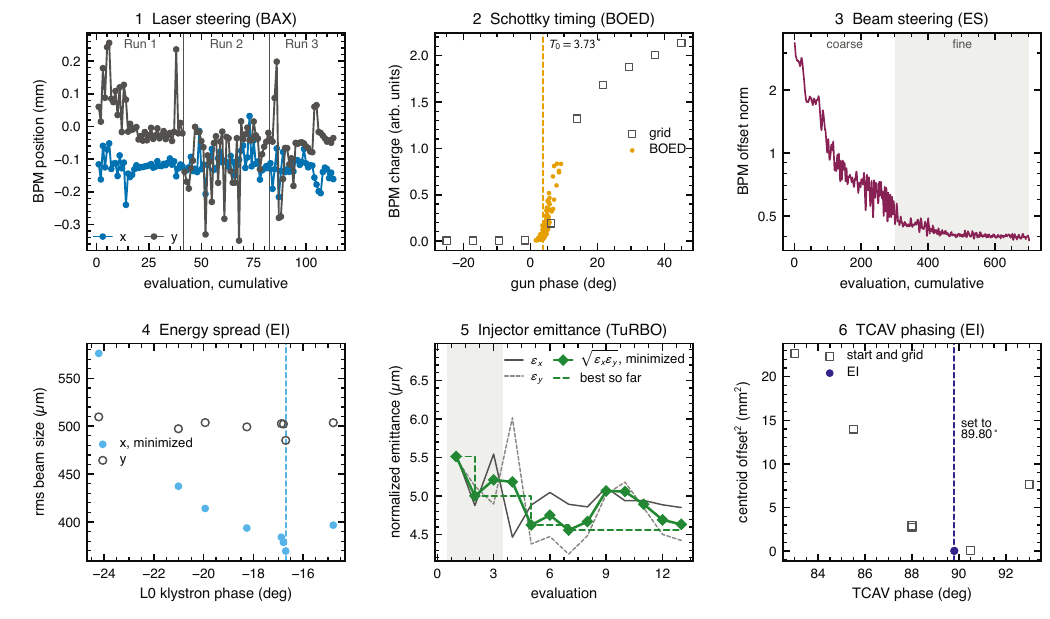}
\caption{\textbf{Agent-driven FACET-II injector startup from a deliberately detuned state.} The agent has a set of tuning tasks and associated algorithms involved in injector startup that it can set key parameters for (setting ranges, hyperparameters, etc.), and it has general instructions on what the requirements and procedures are for injector tuning. For each task the agent checked the machine, decided on the task run configuration for Xopt, submitted it to the Xopt runner, read / evaluated the output log from the run, and selected the next action. For a given task, the agent can decide when to run a follow-up run to fine-tune the current solution and when to move on to the next task. More details on each task and the algorithms available for the agent to use are provided in  Appendix~\ref{app:facet}. The algorithm used for each stage is denoted in the figure title. For the emittance tuning task (5), the grey shaded area denotes the initial samples recorded before the algorithm took over the search. For the beam steering task (3), a run with hyperparameters set for coarse tuning was followed by one with hyperparameters for fine-tuning. Data is from 6 November 2026.}
\label{fig:facet_2nd_run}
\end{figure*}

\begin{figure*}[h!b]
\centering
\input{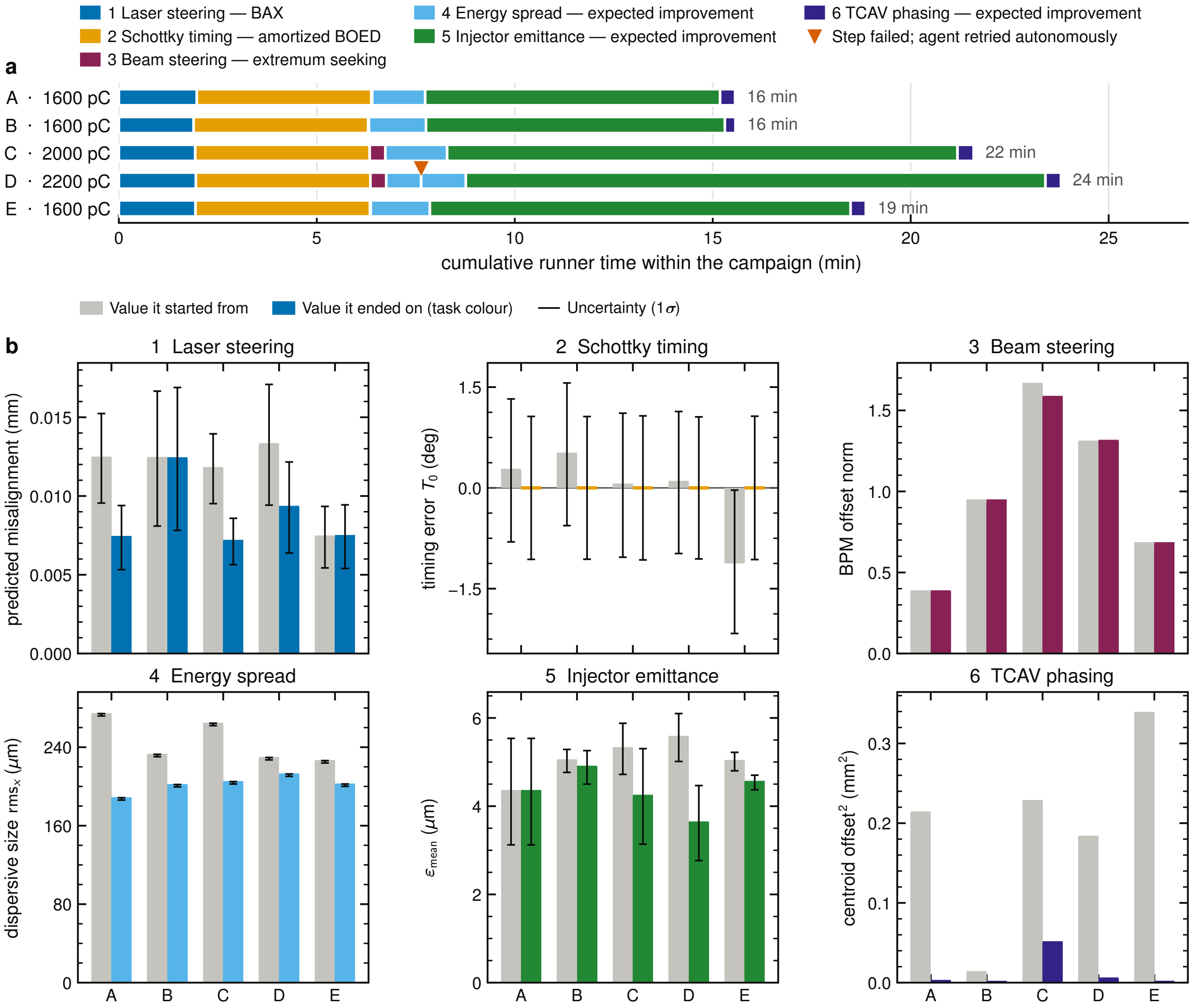}
\caption{\textbf{Five injector start-ups at FACET-II at different beam charges, run by the agent.}  We ran the agent-driven startup several times and for several different beam charges to assess repeatability and get an estimate of typical expected tuning time. For the charge changes, no additional tuning was done before the agent-driven tuning aside from the laser setup needed for charge change. Start-ups are lettered A--E in the order they ran. For runs A and B (both at \qty{1600}{\pico\coulomb}), associated variables adjusted by the algorithm were manually detuned before the run. Note that in some cases (especially for beam steering) the agent did not make substantial changes because the machine was already found to have objective values that met our required thresholds, so it chose to move onto the next task. Data is from 01 July 2026. \textbf{a},~Total time of each task in the start-up process, for each run. The triangle marks a failure during a machine fault, when a klystron phase did not settle in time; the agent identified a transient fault, waited, and ran the task again.
\textbf{b},~The change in output variable of interest for each task in each run. For each start-up, the grey bar is the first value of the task and the colored bar is its final value. 
We attempted to approximate give error bars or uncertainty estimates where feasible; Appendix~\ref{app:facet-errors} explains how these were computed for each task.
 For beam steering, the BPM targets happened to already be within their desired range in some cases (see Fig.~\ref{fig:facet_2nd_run} for an example where substantial tuning was done for this sub-task). Fig.~\ref{fig:facet_2nd_run} shows more detailed algorithm behavior step-by-step for each task. Additional details of each of the run performances are given in Table~\ref{tab:facet-detail}.}
\label{fig:facet-runs}
\end{figure*}

\begin{table*}
\caption{The six tasks of the FACET-II injector start-up, as the agent composed and executed them. Evaluation counts and wall times are the mean and standard deviation over the five start-ups. Beam steering stops after one evaluation when the beam is already aligned (three start-ups) and otherwise uses its full budget of 102 evaluations (start-ups C and D, at 2000 and \qty{2200}{\pico\coulomb}). }
\label{tab:facet-phases}
\footnotesize
\setlength{\tabcolsep}{5pt}
\begin{tabular}{@{}llllrr@{}}
\toprule
 {Task} &  {Actuators} &  {Measured quantity} &  {Algorithm} &  {Evals} &  {Time (\unit{\second})} \\
\midrule
 {1\ \ Laser steering}     &  {mirrors, solenoid} &  {BPM centroid}       &  {BAX}       &  {$32 \pm 0$}     &  {$116 \pm 2$} \\
 {2\ \ Schottky timing}    &  {gun phase}            &  {laser--RF timing}   &  {amortized BOED}       &  {$100 \pm 0$}    &  {$264 \pm 0$} \\
 {3\ \ Beam steering}      &  {14 correctors}        &  {BPM offset norm}    &  {extremum seeking}     &  {$41 \pm 55$} &  {$10 \pm 12$} \\
 {4\ \ Energy spread}      &  {klystron phase}       &  {dispersive size}    &  {BO expected improvement} &  {$9 \pm 0$}      &  {$84 \pm 10$} \\
 {5\ \ Injector emittance} &  {solenoid, 2 quads}    &  {mean transverse emittance} &  {BO expected improvement + TuRBO} &  {$10 \pm 3$}  &  {$638 \pm 192$} \\
 {6\ \ TCAV phasing}       &  {TCAV phase}           &  {centroid offset$^2$} &  {BO expected improvement} &  {$9 \pm 3$}  &  {$22 \pm 3$} \\
\bottomrule
\end{tabular}
\end{table*}

Fig.~\ref{fig:facet_2nd_run} shows the result from each stage for a run where the starting conditions for the FACET-II injector were manually detuned. In a different shift, we investigated the reproducibility of the agent-driven startup under beam charge changes. Fig.~\ref{fig:facet-runs} has a summary of those run results, including the cumulative time spent in each task and total run time, and the start and end values of key quantities for each task. The agent completed five full injector start-ups back to back, at beam charges of 1600, 2000 and \qty{2200}{\pico\coulomb}. Each start-up took 16 to 24 minutes, which is a substantial improvement over manual tuning. In contrast, operators report a typical startup taking 1--2 hours (and in some cases more than that). The final machine conditions in each case are on par with or better than the operations baseline. For the charge changes to 2000 and \qty{2200}{\pico\coulomb}, we do not have a corresponding operations baseline; however, operations staff confirmed the beam conditions obtained were acceptable for delivery. An additional summary of starting and ending objective values for each task is given in Table~\ref{tab:facet-detail}.   The test also demonstrated handling of a fault. One task failed when a klystron phase did not settle in time, and in this case the agent identified a transient machine fault and ran the task again, and the repeated task completed a minute later.

\subsection{ALS: Agent-Planned Injector Tuning}\label{subsec:als}

At the ALS, the injector provides initial beam that is later delivered to the synchrotron, serving numerous scientific beamlines. The beam quality of the ALS depends on the injector performance, and it is desirable to continuously monitor and tune the injector when required to maintain optimal beam quality despite drifting conditions over time.

\begin{figure*}[t]
\centering
\input{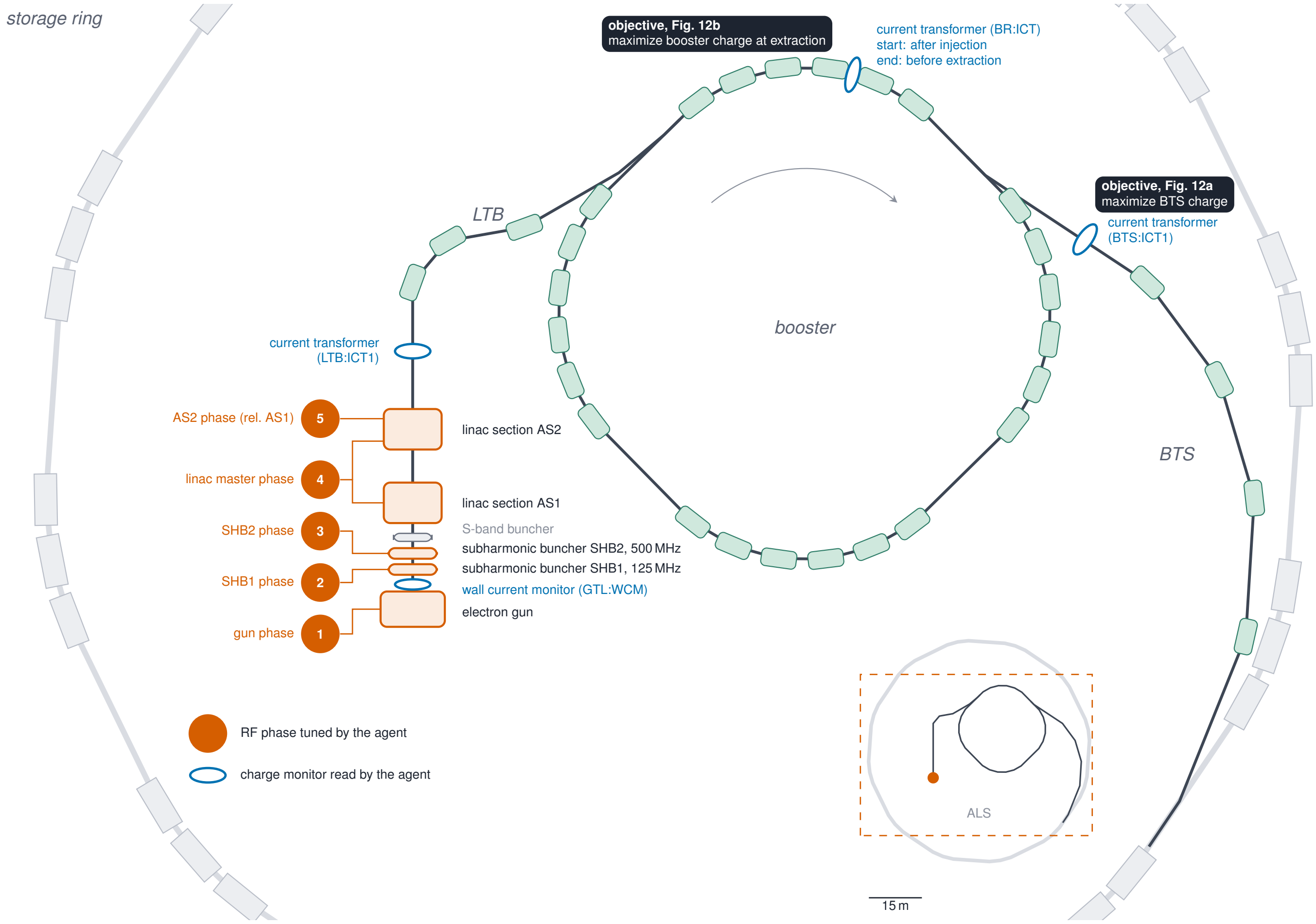}
\caption{\textbf{Layout of the ALS injector.}
The beam goes from the electron gun through the gun-to-linac line (GTL), with SHB1 and SHB2, to the S-band buncher and the linac sections AS1 and AS2. The linac-to-booster line (LTB) takes the beam to the booster. The booster-to-storage-ring line (BTS) has four dipoles and ends at the injection straight of the storage ring. Orange numbers mark the five RF phases that the agent tuned in both runs of Fig.~\ref{fig:als}. Blue ellipses mark the charge monitors that the agent reads. Two of them are run objectives: the BTS charge (BTS:ICT1) in the first run (Fig.~\ref{fig:als}a) and the booster charge at extraction (BR:ICT end) in the second run (Fig.~\ref{fig:als}b). All beamlines and rings are drawn to scale from the lattice models of the facility, rotated so that the linac is vertical. The boxes along the linac mark the injector components and are not to scale. The inset shows the whole facility, and the dashed box marks the area of the main view.}
\label{fig:als-layout}
\end{figure*}

Figure~\ref{fig:als-layout} shows the ALS injector and the parts of it that the agent works with. The electron gun and three bunchers form the bunches. Two of the bunchers are subharmonic bunchers at \qty{125}{\mega\hertz} and \qty{500}{\mega\hertz} (SHB1 and SHB2) in the gun-to-linac line (GTL), and the third is an S-band buncher before the first linac section. The two linac sections, AS1 and AS2, accelerate the beam to \qty{50}{\mega\electronvolt}. The beam then goes through the linac-to-booster line (LTB) to the booster, which accelerates it to \qty{1.9}{\giga\electronvolt}, and through the booster-to-storage-ring line (BTS) to the storage ring. The agent can tune five radio-frequency (RF) phases in the first part of this chain: the gun phase, the phases of SHB1 and SHB2, the master phase of the linac, and the phase of AS2 relative to AS1. It reads the beam charge at four places: with a wall current monitor at the gun output (GTL:WCM), and with integrating current transformers (ICTs) after the linac (LTB:ICT1), in the booster (BR:ICT, with one reading just after injection and one just before extraction), and in the BTS (BTS:ICT1).

The ALS injector effort began with a narrower goal: a single-click system that would run a fixed set of optimization procedures~\cite{ref:apex}, taking specific knobs and objectives from manual to autonomous tuning. Addressing this, however, does not solve the surrounding orchestration needs: evaluating whether the machine needs tuning, deciding which procedure to run, and deciding in what order to proceed. 

To address this, Osprey was given access to live machine readbacks, retrieved reference documentation, and the written tuning procedures, and allowed to compose plans based on that knowledge~\cite{ref:martino-ipac26}. An operator can now issue a high-level request (``tune the injector'') and the agent first checks, from charge readbacks along the injector chain (gun output, after the linac, booster injection and extraction, and the BTS), whether tuning is needed at all and how far the machine is from its normal operating point. It then proposes the optimization procedures that fit that state: a staged start-up when the injector is down, and a close-bounds refinement when the injector is already delivering beam. The agent decides from the machine state whether to intervene at all, which kind of intervention fits best, and when to stop the intervention. 

We demonstrated this process in an agent-driven session on the live ALS injector. The agent assessed the machine and found it was delivering at reduced charge. In response, it composed a close-bounds plan: it would use five gun and linac RF phases to adjust the BTS charge, set variable bounds narrowed to \qty{+-5}{\percent} of each variable's operational range, and use the extremum seeking (ES) algorithm~\cite{ref:scheinker-es} to adjust the variables to restore the charge. Once composed, it waited to dispatch the plan until an operator reviewed and approved it. In Osprey, each element of the plan was presented with the associated reasoning: refinement rather than the start-up process was chosen because beam was present; the five RF phases were the knobs that the deployment memory specifies for injector tuning, and they belong to the variables that the optimization service has validated for automated control; and ES was chosen because it is well-suited to local fine-tuning on noisy/drifting objectives and does not need any previous data or model of the machine. ES was also the preferred option in the deployment memory, because it had succeeded in earlier ALS runs (Appendix~\ref{app:als}). 

\begin{figure*}[h!t]
\centering
\input{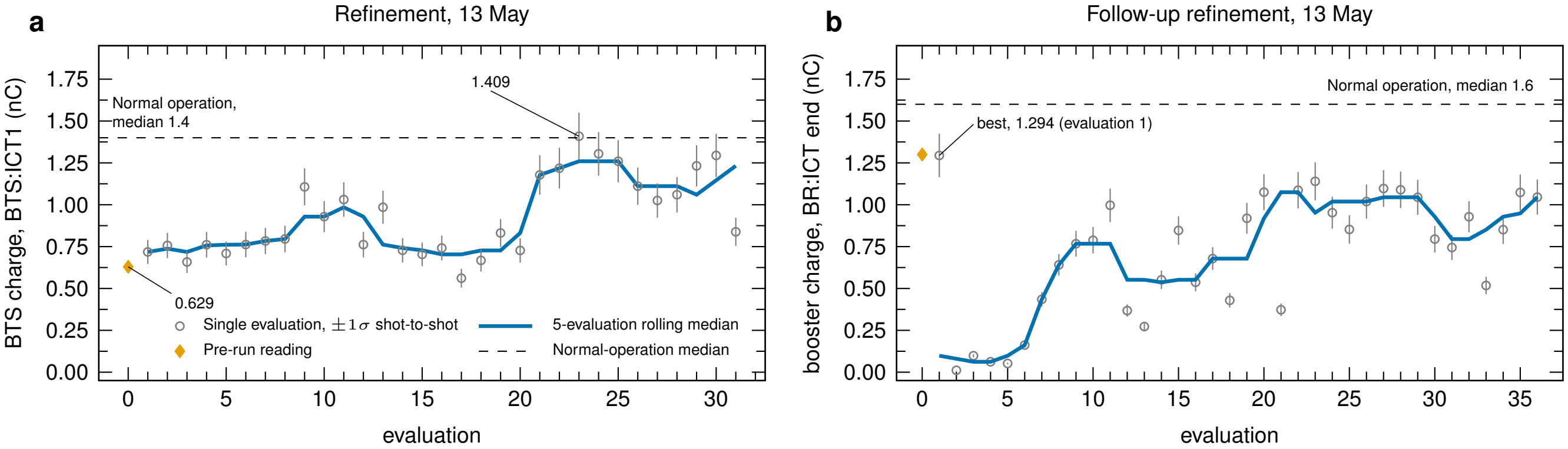}
\caption{\textbf{Phase tuning of the live ALS injector on 13 May 2026.}
Both runs tuned five gun and linac RF phases, each within \qty{+-5}{\percent} of its operational range. Each point is one evaluation. The error bars are \qty{+-10}{\percent} (1$\sigma$), the shot-to-shot scatter of a single reading on 13 May (Appendix~\ref{app:als}). The blue line is the median of five neighboring evaluations, the diamond is the reading before the run, and the dashed line is the median in normal operation, January to June 2026 (Appendix~\ref{app:als-knobs}).
\textbf{a}, Extremum seeking on the BTS charge. The setpoint of the best reading, at evaluation~23, was applied at the end.
\textbf{b}, Follow-up with upper-confidence-bound Bayesian optimization ($\beta = 2$) on the booster charge at extraction, with six initial samples and 30 iterations, all inside the bounds. No evaluation exceeded the first, so the starting setpoint was kept.}
\label{fig:als}
\end{figure*}

In the demonstration, the BTS charge rose from 0.629 to \qty{1.409}{\nano\coulomb} at iteration~23 (a factor of ${\sim}2.2$), and the run ended at that setpoint (Fig.~\ref{fig:als}a). This brought the BTS charge back to its normal level. In normal operation, the median BTS charge from January to June 2026 is \qty{1.4}{\nano\coulomb}, with an interquartile range of 1.2 to \qty{1.6}{\nano\coulomb} (Appendix~\ref{app:als-knobs}). The best reading of the run, \qty{1.409}{\nano\coulomb}, is inside that range.

The agent then read the structured run summary and proposed a follow-up refinement, with the bounds re-centered on the new setpoint. Its plan changed two things. The first was the objective. After the best setpoint was applied, the agent looked at the archived BTS charge. With one bunch about every \qty{1.3}{\second}, a few readings at that setpoint were already in the archive when the agent reviewed the run, and they varied strongly from shot to shot. The agent took this as a sign that the BTS monitor itself was noisy, and that the best reading of the first run could partly be a favorable shot. For this reason it moved the objective to the booster charge at extraction, a monitor earlier in the chain that it expected to read more steadily. The second change was the algorithm. ES is a local method, and the agent wanted to check whether a better point lay near the one that ES had found. It chose upper-confidence-bound Bayesian optimization, which samples the whole window. The operator approved the second run in the same way, and after it the agent concluded the session (Fig.~\ref{fig:als}b).

In the follow-up run, no evaluation exceeded the first, so it is reported as finding no improvement.
While it sampled the window, the charge dropped to near zero for a few evaluations and then recovered within the same \qty{+-5}{\percent} bounds (Appendix~\ref{app:als}).

The change of monitor did not make the objective less noisy. On the day of the session, a single reading of either charge scattered by about \qty{10}{\percent} from shot to shot (1$\sigma$, Appendix~\ref{app:als}). Two monitors at different places along the chain show the same relative scatter, so most of it comes from the beam charge itself. The scatter is also not the same everywhere in the window. Some setpoints give a less stable beam than others, and the best setpoint of the first run was one of them. The agent therefore saw a real effect, and its remedy was a reasonable one to try, but the diagnosis was wrong: the noise belonged to the setpoint, and the booster monitor measures the same beam. A more useful change would have been to take several shots at each setpoint and to optimize their mean together with their spread, so that the optimizer prefers stable setpoints. The runs took one shot per setpoint. As for the agent's concern about the first run, its rise, a factor of about 2.2, is much larger than the typical scatter of \qty{10}{\percent}, so a favorable shot cannot explain it.

The agent lowers the barrier to injector tune-up, reaching operator-level results while collapsing involvement to high-level approval at the orchestration checkpoints: approving and dispatching the plan, and accepting or reverting the result after the run.

\section{Discussion and Conclusion}\label{sec:conclusion}

We experimentally demonstrated agent-driven autonomous accelerator tuning and complex task orchestration at three accelerator facilities, highlighting several novel capabilities with increasing degrees of autonomy:
(1) at LCLS, we demonstrate agent-driven task setup from a natural-language command, automatic hyperparameter tuning and strategy formation from diverse information sources to improve algorithm performance, and execution of a high-dimensional tuning campaign that otherwise would have been infeasible for practical day-to-day use;
(2) at FACET-II, we demonstrate that an agent can conduct multi-step start-to-end orchestration of different tasks for autonomous injector startup;
and (3) at the ALS, we demonstrate agent-planned injector state monitoring, intervention decision-making, and operation.

In each case, the beam quality and tuning speed meet or exceed operator performance. In several cases, new tuning capabilities that were previously out of reach are enabled.

These demonstrations show that major long-standing barriers to using well-validated optimization and control algorithms in the control room in practice can be removed through agent-driven orchestration, and that agents can drive multi-stage machine tuning and startup campaigns.  The accelerator-side payoff is a lower barrier to achieving peak performance.

To our knowledge, the LCLS ES demonstrations are the first experimental demonstrations of an agent that selects the hyperparameters of an online optimization/control algorithm for an accelerator and improves the achievable result on the machine. Furthermore, we do so in two ways: one that leverages an existing machine model and one that assumes no model is available.  Additionally, it appears that by synthesizing the relevant literature and combining it with information about the specific implementation of ES in Xopt, a new analytic rule of thumb for ES hyperparameter tuning may have been found, making it easier to quickly adjust the hyperparameters from a probe run. Speaking specifically for LCLS, this will have a substantial impact on improving the day-to-day use of ES in the control room for tuning the FEL pulse intensity.

The agentic approach for the high-dimensional tuning campaign for LCLS also makes it feasible to adjust more of the controllable variables on the accelerator simultaneously, resulting in better FEL performance than is possible using the standard tuning strategy of only adjusting individual families of quadrupoles at once. This type of machine-wide tuning enables better FEL performance, but is almost never done in practice due to the complexity of setting it up manually.  This is enabled by the agent-driven adjustment of setting ranges, algorithm choices, and hyperparameters, based on the archived run history, current machine behavior, and the provided skills and knowledge pack with information about the facility and tuning algorithms. 

In the FACET-II demonstration, the improvement in speed of injector startup and demonstrated degree of autonomy can facilitate faster, easier, and more consistent overall beam delivery for users, and enable operators and physicists to focus more of their limited time budget for setup on harder downstream tasks.  To our knowledge, an agent has not orchestrated and supervised an accelerator start-up before.  Future work is aimed at extending this downstream to the linac and experimental interaction regions, as well as extending the same approach to the injectors for the normal-conducting and superconducting LCLS accelerators.

The ALS demo extends this to continuous monitoring and intervention: the agent monitors performance and can decide whether to intervene and which intervention path to take. The agent decides whether tuning is needed, which procedure fits the current state, and how to configure it, making those decisions by drawing on live machine state and retrieved reference documentation. The agent also decided when to stop, proposing follow-on runs itself and concluding the session when it was apparent that no additional performance gain is likely.

Finally, we repeated the demonstrations across multiple beam times, ranging from May 2026 to November 2026. The results shown here are  capability demonstrations that are repeatable and robust to machine changes over time.

Each of these demonstrations also uses a shared agentic harness / software stack for reasoning (Osprey) and modularly connects this to the lower-level mature optimization/control tools (Badger/Xopt). In doing so, we have also shown experimentally that linking a mature set of optimization tools to a reasoning agentic layer can help close the orchestration gap: the agent takes over the decisions around each optimization run, and together the two form an autonomous tuning capability that can scale to large tuning campaigns for accelerator facilities.  This also highlights the utility of leveraging many well-validated automated routines for individual tasks in tandem, including both standard feedback/control algorithms and ML algorithms where appropriate. 

What the agent is trusted to decide can be gated in the lower-level optimization/control layer, so a facility can adopt the system at the trust level its operations culture supports. This approach also facilitates trust and human-agent cooperation: the agent-driven runs use the same tools and appear in the same dashboards as manual / human-driven ones, plans are schema-validated and human-readable before dispatch, and at the moment every run ends at an explicit commit-or-revert. Beyond accelerators, the same division of labor, a reasoning agent gated by human approval on top of trusted domain tools, offers a template for agentic AI at other safety-critical experimental facilities.

Overall, this approach stands to improve the speed and quality of beam delivery at accelerator facilities. At machines that need to change configurations frequently, such as LCLS and FACET-II, the entire machine needs to be rapidly re-tuned to deliver high-quality beams to users, often under substantial time pressure. In addition, machines like these are often pushing the limits of beam generation with novel operating modes (e.g., attosecond pulses, multi-bunch operating modes, customized beam phase spaces). Improving the speed and reliability of routine beam delivery tasks helps ensure more time can be spent on scientific experiments, novel operating mode development, and other types of adjustments (e.g., novel hardware interventions) to get even higher beam quality. At LCLS, extending the high-dimensional tuning campaign demonstration to additional sub-systems (e.g., beyond quadrupole / FEL pulse intensity tuning) may also enable unprecedented accelerator performance, and will be a subject of future study.

\begin{acknowledgments}
This work was supported by the Director of the Office of Science of the U.S.\ Department of Energy under Contract No.~DE-AC02-05CH11231 (LBNL) and the U.S. Department of Energy Office of Science, Basic Energy Sciences under Contract No. DE-AC02-76SF00515 (SLAC) and High Energy Physics under FWP 101247 ``Hardware-Aware AI'' (SLAC / JLab). Some developments for Osprey were supported out of the Genesis ModCon MOAT (``Multi-Office Accelerator Team'') seed project (SLAC / JLab / LBNL).

LLMs were used to assist in creating code for some of the figures displaying the results; the code was validated and reviewed by the authors (and is available on our github repo listed below). LLMs were lightly used to assist parts of the manuscript drafting and editing process.

We would like to acknowledge the FACET-II team for many fruitful discussions, especially Spencer Gessner, Brendan O'Shea, Yiheng Ye, and Claudio Emma. Many thanks also to Spencer Gessner and Brendan O'Shea who suggested pursuing automated injector tuning. Many thanks also to Chris Garnier for contributions on the virtual accelerator that was used for FACET-II automation development. We also thank Alexander Scheinker and Alan Williams from Los Alamos National Lab for some discussion on our ES hyperparameter tuning results. Finally, we also would like to thank Fuhao Ji for useful discussions and collaborations on related autonomous tuning efforts for SLAC MeV-UED. 

\end{acknowledgments}

\section*{Data availability}
Data and code needed for figures are available on request. Osprey, Badger, and Xopt are all open source software packages used. Additional relevant data and code can be made available upon reasonable request and at the discretion of the authors.

\section*{Author contributions}
\noindent
\textbf{Conception and study design:} T.H., Zh.Z., G.M., R.R., D.R., and A.L.E. conceived of the overall study. Zh.Z., Zi.Z., D.R., T.H., and A.L.E. designed the LCLS study. Zh.Z., Z.B.,  R.R., and A.L.E. designed the FACET-II study. G.M., T.H., S.C.L. designed the ALS study.  T.H., D.R., and A.L.E. provided programmatic support and overarching guidance. \par\vspace{\baselineskip}

\noindent
\textbf{Code and implementation:}  G.M., T.H., Zh.Z. created the requisite Osprey tooling and interfaces. R.R., D.K., and Z.B. developed and tested the Xopt algorithms and routines used in the FACET-II demonstrations; R.R. led the Xopt automated startup development and handoff to the agent. S.K. and S.G. developed the amortized BOED algorithm used for Schottky timing. \par\vspace{\baselineskip}

\noindent
\textbf{Experimental demonstrations:} Zh.Z., Zi.Z., and A.R. conducted the LCLS demonstrations. Zh.Z., Zi.Z., Z.B., T.H., G.M., R.L., J.P.G.A, R.R. and A.L.E. conducted the FACET-II demonstrations. G.M. conducted the ALS demonstrations. \par\vspace{\baselineskip}

\noindent
\textbf{Manuscript preparation:} G.M., Zh.Z., Zi.Z., T.H., D.R., and A.L.E. jointly outlined the manuscript. G.M., Zh.Z., R.R., and A.L.E. wrote the manuscript. G.M., Zh.Z., R.R., T.H., D.R. and A.L.E. edited the manuscript. Zh. Z., G.M., and A.L.E. created the figures. 
All authors reviewed, gave feedback on, and approved the final manuscript. \par\vspace{\baselineskip}

\section*{Competing interests}
The authors declare no competing interests.

\appendix

\section{Osprey Agent Details}\label{app:osprey-detail}

\subsection{Getting Information to Osprey: Memory, Skills, and Knowledge Packs}

One challenge for AI agents centers around optimally ensuring sufficient contextual / domain information is available to them for decision-making, while not using up context windows unnecessarily. In this work, we took several approaches: storing information in agent memory, creating custom skills, and creating summarized ``knowledge packs'' from broader resources (journal articles, documentation from code, etc.).

\subsubsection{Knowledge Packs and Agent Memory}\label{app:als-memory}

For the LCLS and FACET-II tuning cases, we needed to give Osprey information about optimization algorithms from the literature, algorithm implementations in Badger/Xopt and how to use them, information from operators about how to properly add beam loss constraints (for LCLS) and information about how FACET-II startup is conducted (for FACET-II). From the various documentation sources, this information was distilled into knowledge packs and skill files that were made available to Osprey.

For example, for the LCLS runs the agent had access to a small knowledge pack ($\sim$3300 words) consisting of short documents covering practical LCLS-relevant instructions on algorithm selection, hyperparameter defaults, whether to maximize or minimize different objectives of interest, and the beam loss limits and their associated PVs to use as constraints. Information from the literature (e.g., papers describing tuning algorithms) is distilled into a short note with relevant details and a citation. The information sources have a priority ranking: facility-reviewed, distilled from authoritative sources, or provisional. A live reading of the machine outranks information from a real past run. Any process variable named is verified live before being used in a routine.

The process of producing both skills and knowledge packs in some cases had several stages. For example, for ES hyperparameter tuning, journal articles on ES were provided alongside the Xopt code base with its own ES implementation. This was distilled in a separate Claude Code Opus 5 session into a succinct knowledge pack. Information from the knowledge pack alongside testing of various hyperparameter tuning schemes on the FEL surrogate model was then used to create an ES hyperparameter tuning skill. This was later integrated into the broader machine tuning skill set that was provided to Osprey for use on the real machine.

At the ALS, the deployment keeps a memory that persists across sessions. A separate Osprey chat session was used to introduce the agent to the various tools and information sources at its disposal to read machine information, run optimization algorithms, etc., as well as instructions on how evaluation of the injector status and possible interventions should proceed depending on the cases encountered. This was then put into agent memory and made available for the next Osprey sessions where the agent was asked to monitor/operate the injector. Standing instructions from operators, and what the agent learns about how an interface behaves, go into the same memory. In a test session, the agent surveyed the interface of the optimization service and wrote instructions for its use there, and the reported session applied them (Appendix~\ref{app:als}).

\subsubsection{Skills: tuning procedures written as documents}

Instructions for the agent are written in ordinary language in Markdown files. A skill is a document naming the procedure, when it applies, and the steps to follow, with the tools each step may call. An operator can read and (if need be) edit a skill before it runs.

For example, we included skills to:

\emph{Compose one routine.} (1)~Search the archive for past runs on the same objective and extract their recipes. (1b)~If the archive returns little, consult the offline knowledge pack instead.
(2)~Reason about knobs, algorithm and hyperparameters, presenting the argument before acting. (3)~Reconcile against the live machine, intersecting the optimizer's soft bounds with each device's hardware limits. (4)~Show a
provenance table naming the source of every value. (5)~Offer to run it, and never  run without an explicit go-ahead.

\emph{Run a campaign.} The agent collects an objective and an evaluation budget, ranks candidate knobs by their historical influence, and groups them into stages by descending influence. It shows the plan, then for each round drafts a routine, launches a single optimizer window, polls the live evaluations every few
seconds, and judges convergence from the trend. When a round ends it asks whether the optimizer converged or merely reached the edge of the range it was
given, widening and retrying in the second case. It reports the best point but deliberately does not apply it, leaving that decision to the operator.

\emph{Compose a multi-step start-up.} The agent reads the request, checks that the machine is in a fit state for the step, writes the step as a short machine-readable workflow, and hands that to the facility's own verified runner. It then follows the log, reports what happened, and classifies any failure before deciding what to do next. The composed workflow is the object the operator approves, which keeps the whole
proposal legible in one place.

We leveraged both human-written skills and skills that were condensed in separate Claude Code sessions to make optimal use of context windows (all were subsequently reviewed by a human).

\subsubsection{Tools: a fixed menu}

The agent cannot type commands at the machine. It calls tools, which are ordinary functions grouped into servers, each with a schema and a docstring written for the model rather than for a programmer. Beyond the general servers that read the control system, run sandboxed Python and save artifacts, we also include: one exposing the optimizer's run archive, live values and routine drafting; one exposing the FACET-II tuning stages; and one exposing the facility runner. For example, at LCLS the agent has access to the accelerator archives and Badger/Xopt run history, as well as the ability to run Badger. At FACET-II, the agent also has access to a custom Python runner that runs Xopt (instead of going through Badger).

We imposed some design rules for tool calls. Tools return bounded, structured data rather than whole tables. 
Errors come back as values with actionable messages. Every returned value carries its provenance: a live read is labeled as such. Any time an intervention would be made on the live machine, the agent asks an operator to confirm; the scope of this is adjusted depending on the particular case at hand ahead of time. For example, for FACET-II the agent had to display an initial run plan for the whole injector startup, which a human approved. If deviations from the plan were warranted during the run, the agent asked for confirmation from a human to proceed.

\subsection{Control Room Deployment}

\subsubsection{SLAC Control Room}

Access to a production accelerator control room is usually restricted for security reasons.
At SLAC,  hosts have no direct route to the internet and reach outside services only through a site proxy. We therefore build the agent and its dependencies on a networked cluster and then move them to the production system. In our tests, the agent uses frontier models (for example, Claude) as its reasoning backend through SLAC's AWS Bedrock services and a secure proxy.

The Osprey agent has an ordinary account on the same host that an operator logs into, and has access to the same installed tools and archives of past runs that an operator would.
To start an optimization, the agent launches the same version of Badger that an operator uses, on the standard Accelerator Control Room computer displays. The operator sees and has access to the Badger window, with live progress plotting and controls (including the ``Stop run'' button).

Because Osprey acts on the machine through the software already in production, the existing safety limits built into EPICS, Badger, and the MPS are respected. The Osprey agent's actions are limited in several ways. First, it cannot set any EPICS PV directly; its only way to change the machine is a bounded optimization run through Badger and Xopt. Second, a run can use only files that the agent wrote into its own directory or files from the run archive, so the agent cannot execute arbitrary files on the host. Third, shell and web access are denied.

\subsubsection{ALS Control Room}\label{app:als-deploy}

At ALS the Osprey agent runs as a containerized service on an ALS applications server. A container gives a pinned environment that is easy to roll back and does not depend on what is installed on any one machine.
The agent reaches the machine only through the tool servers deployed next to it, with their own EPICS channel-access connections. The agent accesses frontier models through an ALS AWS Bedrock instance and a secure proxy.

The agent has three sources of information.
The first is the live machine, read as EPICS values through the Osprey tool layer.
The second is a document store. It holds documentation about the structure of the machine and general procedures, including the written tuning procedures of the ALS injector. The third is the ALS electronic logbook. Each tool runs in its own Docker container, and the agent reaches it through an MCP server.

As with the SLAC deployment, the Osprey agent cannot write to PVs directly, and shell and web access are denied. The agent has a Python code execution tool. Its only way to change the machine is a bounded run of the optimization service (Appendix~\ref{app:als}). For ALS, the service enforces the capability scope of each tool itself, so a session opened with read-only or simulator scope cannot reach the live machine.

\subsection{What a session looks like}

The operator can interact with the agent through the chat window at any time.

For the LCLS cases, a session starts with one request in plain language, for example a request to maximize the FEL pulse intensity on a named group of quadrupoles. The agent first reads three sources: the run archive for past runs of the same objective, the knowledge pack, and the live machine for the present values of the knobs and of any constraint channel. It then shows a proposed routine in which every value carries its source, and it waits for approval. After approval, it opens the routine in Badger, follows the run, and reports the result. In a campaign it then proposes the next round, for example a new hyperparameter value or the next quadrupole group, and the operator approves or redirects it.

 The FACET-II sessions were similar. The operator asks for a full start-up of the injector given particular beam parameters to achieve (or using default parameters), and the
agent checks the machine, composes the steps and asks for approval. Upon approval, it runs the six phases for injector startup, narrating the progress and performance so far at each step, and reporting a before-and-after table at the end.

For the ALS, no tuning objective was named. The operator only asks the agent to tune the injector, and Appendix~\ref{app:als} describes how the session proceeds from there.

\subsection{Recovering from failures and taking direction mid-run}

When a step is aborted for some undetermined reason, the agent restores the machine snapshot taken
before anything was adjusted, and the agent then tries to identify what happened before
touching anything else. If the failure is due to an unexpected argument or an invalid value in the agent's own composition of the run, it fixes and re-submits it. If a machine problem is detected (e.g., a readback issue or settle timeout), the agent may retry once unchanged. In the case of recorded MPS trips, the agent can try again once the MPS trip is cleared. For example, we encountered one case where a klystron phase would not settle. The agent identified this issue and then relaunched the same step, which proceeded without error. In another example, a cavity fault that persisted across two attempts was reported to the human observer to correct, which was the proper thing to do. We also encountered cases where there were MPS trips unrelated to our tuning activities that the agent had to pause for.

 Adjusting plans based on operator direction is also an important aspect of the agent-driven runs.  Across the SLAC sessions we had a few cases of this: operators rejected a proposed stage on physics grounds and had it replanned within about half a minute, operators asked for ranges to be expressed relative to the present setpoint rather than in absolute units, operators reported that the machine state had changed and had the whole proposal rebuilt from fresh readings in under two minutes, and  operators chose between two options the agent offered when an algorithm turned out not to support constraints. None of these required editing a
configuration file or any other customization beyond interacting in natural language with the agent through the chat window.

There are some limitations to this at present. A running measurement cannot be interrupted partway, so a
stop request is honored only at the next step boundary (e.g., if it is requested that a stop occur partway through an emittance measurement during emittance optimization, the agent will stop once that emittance measurement is finished). When the operator
asks for something the chosen algorithm cannot express, the agent presents options rather than substituting an equivalent algorithm itself.

\begin{figure*}[t]
\centering
\includegraphics[width=\linewidth]{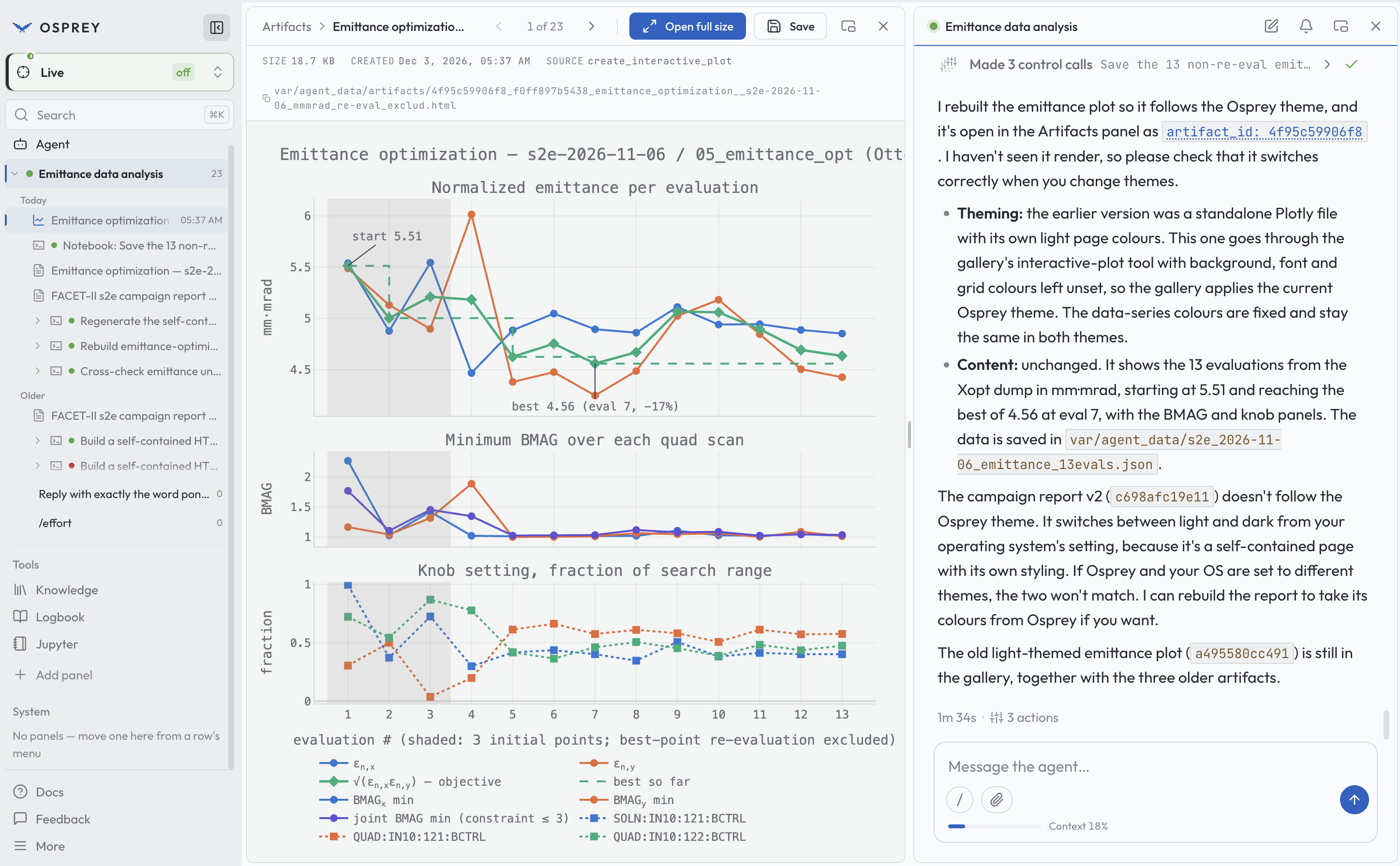}
\caption{\textbf{Analysis of an emittance step in the Osprey web interface at FACET-II.}
Left: the session and the artifacts that the agent made in it, several notebooks that read the scan files and an interactive plot.
Center: the plot, with the emittance for each evaluation (top), the minimum BMAG in each plane (middle), and each knob as a fraction of its search range (bottom).
Right: the agent that produced the plot.}
\label{fig:osprey-session}
\end{figure*}

 Figure~\ref{fig:osprey-session} shows the web interface of a newer Osprey deployment at FACET-II.
In this session the agent analyzed the emittance step of that run.
It read the raw files of the step, which hold one quadrupole scan per evaluation, and plotted the emittance, the matching parameter BMAG and the knob settings for each evaluation.
It then gave its reading of the plot: the geometric-mean emittance fell by about \qty{17}{\percent} and did not improve after the seventh evaluation, no knob reached a limit of its range, and the BMAG constraint never limited the search.

\section{Details on the LCLS Extremum Seeking Study}\label{app:lcls-es}

\subsection{ES implementation and hyperparameter tuning}

Xopt implements extremum seeking (ES) as in Ref.~\cite{ref:scheinker-es}. The Xopt implementation was previously contributed to Xopt by Alexander Scheinker, an ES expert at Los Alamos National Lab.

The Xopt implementation normalizes each knob to $[-1, 1]$ over a specified search box. At step $n$, knob $j$ moves by
\begin{equation}
\Delta p_j = a_n\, s\, \omega_j\, \Delta t \,\cos\!\left(\omega_j n \Delta t + k J_n\right),
\label{eq:es-step}
\end{equation}
where $J_n$ is the objective of the last evaluation, $k$ is the gain, $s$ is the dither amplitude (\texttt{oscillation\_size}), and $a_n = d^{\,n}$ for a decay rate~$d$. The second knob of each pair uses a sine in place of the cosine. Xopt fixes the frequencies $\omega_j$ between 1 and 1.75 and the time step $\Delta t = 2\pi/(10\,\omega_\mathrm{max})$; for four knobs, $\omega_j \in \{1, 1.75\}$ and $\Delta t = 0.36$.

In order to create a hyperparameter tuning skill, a separate session using Claude Code  Opus 5 was used to ingest both literature on ES and the entirety of the Xopt documentation, including its ES implementation. It was then instructed to (1) analyze these background materials to come up with hyperparameter tuning guidelines for the Xopt implementation of ES and (2) test/validate these on the surrogate model of the LCLS FEL.  It was also asked to create a distilled ``knowledge pack'' that could be efficiently referenced in future sessions. The hyperparameter tuning skill and knowledge pack were then provided to Osprey to use during live machine tuning at LCLS.

In order to efficiently conduct hyperparameter tuning, the agent came up with a seemingly new analytic heuristic for the ES implementation. It defines an observed ``loop authority'' value $A$ which provides an indication of which algorithm terms are dominating the ES behavior based on an initial probe of the system responses. At each step, the phase advances by $\omega_j \Delta t$, and a change $\Delta J$ of the objective shifts it by $k\,\Delta J$. The loop authority is defined as the ratio of these two shifts,
\begin{equation}
A = \frac{k\,\sigma_{\Delta J}}{\bar\omega\,\Delta t},
\label{eq:es-authority}
\end{equation}
where $\sigma_{\Delta J}$ is the standard deviation of the change of the objective between successive evaluations and $\bar\omega$ is the mean dither frequency. If $A \ll 1$, the feedback gain is too weak and the knobs circle around their starting point.  If $A \gg 1$, the feedback gain is too aggressive and the randomness in the objective response dominates. It is optimal for $A$ to be approximately 1.

\begin{figure*}[t]
\centering
\input{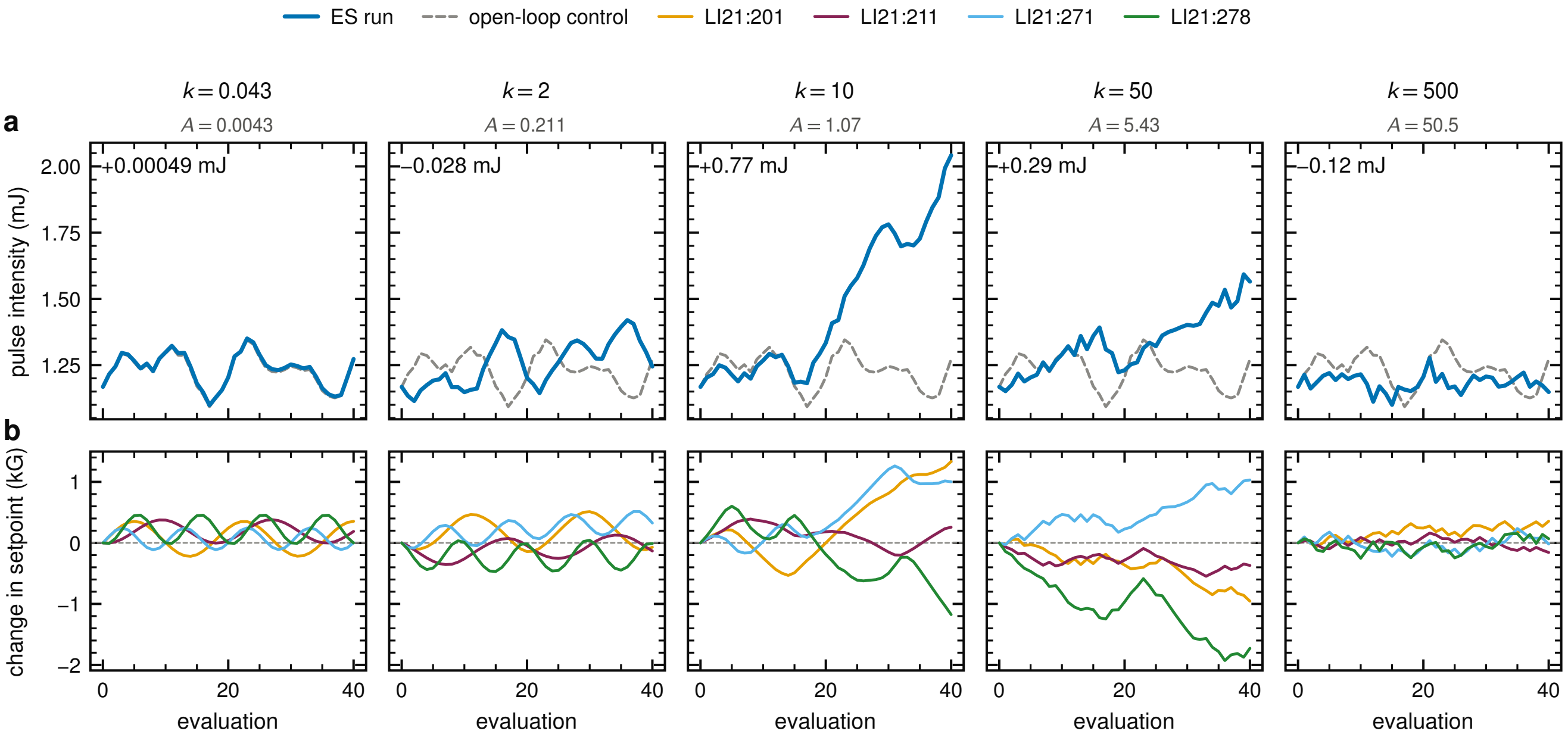}
\caption{Example series of agent runs assessing impact of ES hyperparameters on the LCLS FEL surrogate model for the LI21 quadrupole family. The agent was also assessing its hyperparameter tuning heuristic synthesized from the literature and the Xopt ES implementation.}
\label{fig:es-lcls-hypers}
\end{figure*}

For hyperparameter tuning, a probe can be run on the real or simulated system and adjustments made based on the observed response. One probe run at any gain $k_0$ measures $A_0$, and the gain $k_1 = k_0/A_0$ gives $A \approx 1$. This was tested on the LCLS FEL surrogate for different hyperparameters, with results shown in Table~\ref{tab:es-plan} and Fig.~\ref{fig:es-lcls-hypers} confirming the validity of the approach for this case.

The logic for this hyperparameter tuning heuristic is consistent with the descriptions of how ES works and previous discussions across several papers about the reasoning behind different hyperparameter choices. It appears to be a quantitative, probe-based use of the previously-described heading-rate picture of bounded ES (see Eq. 141 in \cite{SCHEINKER2024111481}). The loop authority compares the two terms of the heading-rate equation of bounded ES, evaluated across measured objective changes. Prior guidance requires $\omega \gg k$J for the averaging approximation (see \cite{ref:scheinker-es2013} Eq. 27). This new heuristic instead sets $k$ from a single probe so that $A \approx 1$. Following previous guidance (see \cite{ref:scheinker-es2013} Eq. 27) for the FEL case provided a $k$ that was around 100$\times$ smaller than the optimal values found in this study using the new heuristic.

In summary, the new elements appear to be: using the measured step-to-step  variation of the objective including noise to calculate the updated $k$, targeting $A \approx 1$ rather than a limit, and providing the single probe based update heuristic $k_1 = k_0/A_0$. 

\begin{table}[t]
\caption{\textbf{ES hyperparameter tuning on the surrogate model of the FEL}. Gain: the final pulse intensity of the run minus that of an open-loop control run with the same dither and noise.}
\label{tab:es-plan}
\footnotesize
\setlength{\tabcolsep}{4pt}
\begin{tabular}{@{}rrrl@{}}
\toprule
$k$ & $A$ & Gain (\unit{\milli\joule}) & Assessment \\
\midrule
0.043 & 0.004 & $+0.001$ & open loop  \\
2 & 0.20 & $-0.028$ & under-powered  \\
10 & 1.05 & $+0.76$ & best performance \\
50 & 5.4 & $+0.30$ & dither no longer coherent \\
500 & 50 & $-0.036$ & noise \\
\bottomrule
\end{tabular}
\end{table}

\subsection{Hyperparameter tuning on the surrogate and transferring to the machine}

The original run in Fig.~\ref{fig:lcls-es-sim} used a previously optimized set of ES hyperparameters on the FEL (through extensive hand-tuning): $k = 3$, a dither of 0.05, and a box of \qty{+-7.5}{\percent} around the starting point.   As the machine changed, those previous parameters were no longer optimal.

The agent ran the surrogate with \qty{30}{\percent} shot-to-shot noise, which is the level that the operators measured on the machine. A probe at $k = 2$ gave $A = 0.47$, and $k = 2/0.47 = 4.26$ gave $A = 1.12$. A larger dither (0.15) and a smaller dither (0.067) both did worse than a dither of 0.1.

For the machine test, the agent widened the box to \qty{+-10}{\percent} and set the dither to 0.20 in that box, which gives the same amplitude in kG as 0.1 in the box of the surrogate. The tuned dither, 0.9 to \qty{1.4}{\kilo\gauss}, was 4 to 7 times the dither from the previously optimal values, 0.16 to \qty{0.25}{\kilo\gauss}. At \qty{30}{\percent} shot-to-shot noise, the archived dither was too small to have an impact on the FEL pulse intensity.

\subsection{Hyperparameter tuning on the machine directly}

R1 in Fig.~\ref{fig:lcls-es-machine} used the default gain, $k = 2$, with a dither of 0.05 and a box of \qty{+-15}{\percent}. In R1, $\sigma_{\Delta J} = \qty{0.026}{\milli\joule}$, so $A = 0.105$. The agent set $k = 2/0.105 \approx 19$ for R2 and changed nothing else. In R2, $A$ was about 0.9. R2 performed significantly better than R1.  R1 and R2 differ only in $k$. This alongside the response seen in the figure shows that the hyperparameter tuning was effective.

\section{Details on FACET-II Injector Startup Runs}\label{app:facet}

\subsection{Descriptions of each task}

Each task in the startup is executed via Xopt, a Python library that implements a variety of optimization and control algorithms relevant for particle accelerator tuning. The algorithm choices / application to each startup task and related tooling (e.g., autonomous emittance measurements) were developed separately ahead of leveraging the agent for orchestration. It is worth noting that the individual approaches and software tools used for the FACET-II injector startup tasks in this case have been jointly developed across multiple facilities in addition to FACET-II, including the LCLS injectors for the superconducting and normal-conducting lines, the Argonne Wakefield Accelerator (AWA) at Argonne National Lab, and the MeV-UED beamline at SLAC. Although we do not dwell on this here, the techniques for injector startup are therefore highly transferable between different injector systems.

\textbf{Laser steering:} Laser steering runs Bayesian algorithm execution (BAX) \cite{ayoub2024multipoint} for alignment, similar to the process reported previously for beam optics alignment \cite{roussel:linac24-thpb066}.
In this context BAX aims to adjust two mirror angles that change the location of the photoinjector laser onto the cathode such that beams emitted from the cathode are well aligned with the focusing solenoid that surrounds the injector.
This alignment is identified by scanning the solenoid field and observing the deflection of the beam on a downstream beam position monitor (BPM).
During each optimization iteration the BAX algorithm selects mirror angle and solenoid field settings and measures the resulting horizontal and vertical beam position at the downstream BPM.
Data collected during the optimization process is used to train a Gaussian Process (GP) \cite{ref:xopt-bo} model of the BPM response to the mirror and solenoid parameters which is then combined with a so-called ``virtual objective'' to identify potential mirror settings that lead to minimal changes in the BPM signal as the solenoid field strength is scanned.
After a fixed number of measurements, the optimal mirror settings are then applied to the machine.

\textbf{Schottky timing:} Schottky timing runs amortized Bayesian optimal experimental design (BOED). For this we built on similar methods \cite{klein2026bayesianoptimalexperimentaldesign} that were first tested at  SLAC's MeV-UED beamline. It measures charge against gun phase, doing a 10-shot sweep of the full \ang{70} window, and then refining the phase setting to improve the estimate of the optimal timing. It infers from the shape of the curve the extinction phase, which denotes the offset between the laser and the gun RF.  The routine then removes this offset, converting degrees of gun phase to relative laser timing at \qty{0.9722}{\pico\second} per degree, adding the result to the laser target time, and writing it to the machine. 

\textbf{Beam steering:} The beam steering task uses extremum seeking (ES) \cite{ref:scheinker-es} to adjust 14 steering magnets and minimize the root mean squared (RMS) observed BPM offsets at 7 locations in the horizontal and vertical directions from a central trajectory. 

\textbf{Emittance tuning:} Beam emittance measurement is a tomographic measurement and estimation of the position-momentum phase space area occupied by beam particles in the horizontal and vertical axes. We utilize previously developed autonomous emittance measurements \cite{instruments7030029} to characterize the beam distribution at a given set of machine settings. During this task we optimize the geometric mean of the horizontal and vertical emittances at the PR10571 screen as a function of upstream parameters including the focusing strengths of solenoid and quadrupole magnets.
We also place an observable constraint on the maximum joint (horizontal and vertical) Bmag parameter \cite{Minty:2003fz}, which characterizes the mismatch between the measured phase space distribution and the distribution as defined by the nominal design.
To solve this optimization problem we use Constrained Log Expected Improvement (logEI) as implemented in Xopt.

\textbf{Energy spread minimization:} We minimize the beam energy spread by minimizing the RMS beam size in the horizontal direction at the PR10711 screen with respect to the accelerating cavity phase inside the injector beamline. This screen is located in a dispersive section of the beamline, where (to first order) the horizontal beam size is proportional to the energy spread. Thus, we again use logEI to minimize the RMS beam size in the horizontal direction in order to minimize the energy spread.

\textbf{TCAV phasing:} The goal of transverse deflecting cavity (TCAV) phasing is to adjust the RF phase of the cavity such that the beam arrives at the so-called ``zero crossing'' of the cavity, where the center of the beam longitudinally experiences zero deflection and the front/back of the beam sees a linear kick in the positive and negative directions, respectively. This is achieved by measuring the beam position at a downstream BPM with the TCAV off and then adjusting the phase of the cavity when it is active to minimize the deflection relative to the original measured location. This is done using logEI, with a constraint on fractional beam loss such that the machine protection system is not triggered during phasing.

\subsection{Approximate error bars / uncertainty estimates}\label{app:facet-errors}

Where possible we attempted to put reasonable error bars or predicted uncertainty metrics on our measurements. Each error bar in Fig.~\ref{fig:facet-runs}b is one standard deviation. The routines record different data, so the bar comes from a different source for each task.

\emph{Laser steering.} Here the aim is to minimize the total beam deflection under a solenoid scan (meaning the beam is going through the magnetic center of the solenoid). Because this is constructed as a BAX problem, the algorithm does not minimize a direct reading, it minimizes a property of its model: for a pair of mirror settings, it scans the solenoid inside a GP model that is constructed on the fly, takes the spread of the predicted beam centroid across the scan in each plane, and adds the two planes to form the objective being minimized. After the shift, we refitted the GP model at each data point gathered in each run, using the model configuration stored in the Xopt dump, and evaluated this predicted misalignment. The bar is the mean over 512 samples of the GP posterior, and the error bar is their standard deviation, 0.0015 to \qty{0.0045}{\milli\metre}. Both are predictions of the model, not direct measurements.

\emph{Schottky timing.} The amortized design model maps the 100 charge measurements of a run to a posterior distribution of the timing error, and the routine logs its median. We gave the measurements of each run to the same network again and took the standard deviation of 20{,}000 samples of the posterior. It is $1.06$ to \ang{1.07} in all five start-ups. 

\emph{Energy spread.} The routine records one dispersive beam size per evaluation, from a single image. Its only repeat is the selected phase, which it measures a second time at the end of the task. The difference of two independent readings has twice the variance of one reading. The root-mean-square difference over the five start-ups, divided by $\sqrt{2}$, thus gives one pooled value, $\sigma = \qty{1.2}{\micro\metre}$, which we use for all start-ups. It is barely visible at the scale of the figure. It is also a lower bound: the phase does not change between the two readings, so the repeat includes beam and imaging jitter but not the reproducibility of the phase setting.

\emph{Injector emittance.} Each evaluation is a complete quadrupole scan. We refitted each scan with the fit of the control-room code, which minimizes the absolute residuals in beam size and reproduces the emittance stored in the file. We then bootstrapped the residuals: with the quadrupole settings fixed, we resampled the fit residuals with replacement, added them to the fitted beam sizes, and fitted again, 120 times per scan. The standard deviation of the refitted emittances, divided by their mean, is the relative uncertainty of each plane. For the geometric mean $\sqrt{\varepsilon_x\varepsilon_y}$ that the routine minimizes, we combine the two planes as $\tfrac{1}{2}\sqrt{\sigma_x^2+\sigma_y^2}$, which treats them as independent. Over the 50 scans of the five start-ups, the median relative uncertainty is \qty{7}{\percent}, and five scans are above \qty{30}{\percent}, with a maximum of \qty{40}{\percent}.

\emph{Beam steering and TCAV phasing.} From a quick analysis while the machine was in steady conditions, the BPM readings appear to have appx. \qty{10}{\micro\metre} standard deviation and the centroid offset has appx. \qty{68} {\micro\metre} standard deviation. Both of these are so small as to not be observable on the plots in \ref{fig:facet-runs}.

Additional details of each of the run performances are given in Table~\ref{tab:facet-detail}.

\begin{table*}[t]
\caption{  {\textbf{Per-campaign detail for the three scalar-objective phases of the FACET-II injector start-up.}
Emittance values are the geometric mean $\sqrt{\varepsilon_x \varepsilon_y}$; ``best'' is the lowest value satisfying the matching constraint over the optimization evaluations.  Campaigns are lettered in the order they ran. Campaign F is the start-to-end run of Fig.~\ref{fig:facet_2nd_run}, which started from a deliberately detuned state and was conducted on a different day several months later. Unsurprisingly, the most improvement is seen during a charge change (runs C, D, E) and when starting from a detuned state (F). }}
\label{tab:facet-detail}
\footnotesize
\setlength{\tabcolsep}{4.5pt}
\begin{tabular}{@{}llrrrrrrr@{}}
\toprule
& & \multicolumn{3}{c}{  {Injector emittance (\unit{\milli\metre\milli\radian})}} & \multicolumn{2}{c}{  {Dispersive size (\unit{\micro\metre})}} & \multicolumn{2}{c}{  {TCAV offset$^2$ (\unit{\milli\metre\squared})}} \\
\cmidrule(lr){3-5}\cmidrule(lr){6-7}\cmidrule(lr){8-9}
  {Camp.} &   {\unit{\pico\coulomb}} &   {evals} &   {start} &   {best}
                &   {start} &   {best}
                &   {start} &   {best} \\
\midrule
  {A} &   {1600} &   {7}  &   {4.33} &   {4.33} &   {273.1} &   {187.3} &   {0.213}  &   {0.0013} \\
  {B} &   {1600} &   {7}  &   {5.03} &   {4.88} &   {231.5} &   {200.7} &   {0.012} &   {0.0002} \\
  {C} &   {2000} &   {12} &   {5.30} &   {4.22} &   {263.2} &   {203.7} &   {0.227}  &   {0.0499} \\
  {D} &   {2200} &   {14} &   {5.56} &   {3.62} &   {228.3} &   {211.5} &   {0.182}  &   {0.0044} \\
  {E} &   {1600} &   {10} &   {5.01} &   {4.54} &   {225.1} &   {201.3} &   {0.338}  &   {0.0003} \\
  {F} &   {1600} &   {14} &   {5.51} &   {4.56} &   {414.1} &   {369.6} &   {2.92}  &   {0.0042} \\
\bottomrule
\end{tabular}

\par\vspace{2pt}
\noindent  {\footnotesize $b_\mathrm{mag}$ at the best feasible emittance point: 1.12, 1.15, 1.33, 1.26, 1.32, 1.03 for campaigns A--F. The two lowest absolute emittance values of the shift, 2.84 and \qty{3.08}{\micro\metre}, both violated the matching constraint and are excluded from the ``best'' column. The energy-spread phase used exactly nine evaluations in every campaign; the D entry follows a klystron settle timeout that the agent retried autonomously.}
\end{table*}

\section{Details on ALS Agent-planned Injector Tuning}\label{app:als}

\subsection{Injector, knobs and charge monitors}\label{app:als-knobs}

The ALS injector~\cite{ref:taylor-als-linac,ref:hellert-als-status} starts with a thermionic gun.
Its cathode is driven at \qty{125}{\mega\hertz} from the \qty{500}{\mega\hertz} master oscillator, so the gun emits pulses \qty{2.5}{\nano\second} long, much longer than one S-band bucket.
Five RF phases control how much of this charge is captured and accelerated, and these five phases are the variables of both runs in Fig.~\ref{fig:als}.

The gun phase is the phase of the \qty{125}{\mega\hertz} cathode drive.
It sets when the gun emits relative to the RF of the bunchers and the linac, and it moves on a coarse grid of about \ang{0.58} per step.
The two subharmonic bunchers, SHB1 at \qty{125}{\mega\hertz} and SHB2 at \qty{500}{\mega\hertz}, compress the gun pulse into a single S-band bucket by velocity bunching.
A buncher compresses the bunch only when the bunch center crosses it near the zero crossing of its RF field, on the slope that slows down the head of the bunch and speeds up the tail.
The SHB phases set this timing.
In the linac, the master phase moves AS1 and AS2 together, and the AS2 knob sets the phase of AS2 relative to AS1.
These two phases set where the bunch rides relative to the accelerating crest.
Off crest, the beam gains less energy and leaves the linac with a larger energy spread, and the LTB and the booster lose the charge that falls outside their energy acceptance.
Both linac phases are set through phase-shifter control voltages from 0 to \qty{10}{\volt}.
Each plan allowed \qty{+-5}{\percent} of the operational range around the starting value: \ang{+-16.5} for the gun phase, \ang{+-18} for each subharmonic buncher, and \qty{+-0.5}{\volt} for each linac phase.

The deployment memory (Appendix~\ref{app:als-memory}) specifies these five phases as the knobs for injector tuning.
They belong to the set of variables that the optimization service has validated for automated control.

The agent reads the beam charge, in nC, at four monitors along the chain.
A wall current monitor measures the charge at the gun output (\texttt{GTL:WCM:Charge}).
Integrating current transformers measure it after the linac (\texttt{LTB:ICT1:Charge}), in the booster, and in the BTS (\texttt{BTS:ICT1:Charge}).
The booster transformer gives two readings per booster cycle: one just after injection (\texttt{BR:ICT:Charge:Start}) and one just before extraction (\texttt{BR:ICT:Charge:End}).
A run reads each monitor once per setpoint and does not average over shots.
A single reading of \texttt{BTS:ICT1:Charge} or \texttt{BR:ICT:Charge:End} scattered by about \qty{10}{\percent} from shot to shot (1$\sigma$) on 13 May 2026, the day of the session, or \qty{0.14}{\nano\coulomb} at \qty{1.4}{\nano\coulomb}.
The archive keeps every shot.
The scatter is the standard deviation of the relative difference between consecutive readings, divided by $\sqrt{2}$.
It uses only pairs in which no archived RF phase moved during the preceding minute, and it excludes shots with no beam or partial beam.
The scatter also depends on the setpoint, so this is a value for the day as a whole. At some setpoints, such as the best one of the first run, it is larger.
The same estimate over January to June 2026 gives about \qty{12}{\percent}, with single days between 9 and \qty{19}{\percent}.
The error bars of both runs in Fig.~\ref{fig:als} use the \qty{10}{\percent} of 13 May.
The gun emits a bunch about every \qty{1.3}{\second}, and this rate sets how fast a run can evaluate new setpoints.
In normal operation the chain carries about \qty{8.0}{\nano\coulomb} at the gun output, \qty{5.0}{\nano\coulomb} after the linac, \qty{4.2}{\nano\coulomb} just after booster injection, \qty{1.6}{\nano\coulomb} just before extraction, and \qty{1.4}{\nano\coulomb} in the BTS.
These are medians over the beam-on samples archived from January to June 2026, and the interquartile ranges are 7.9 to 8.1, 4.5 to 5.3, 3.9 to 4.5, 1.3 to 1.8 and 1.2 to \qty{1.6}{\nano\coulomb}, in the same order.

\subsection{Composing, dispatching and judging an injector plan}

Here a session is one conversation between the operators and the agent. A run is one optimization that the optimization service executes, from dispatch until the operator accepts or reverts its result. A session can contain several runs. The session reported in the main text was the second ALS session, and it contained the two runs of Fig.~\ref{fig:als}.

A session opens with a request in ordinary language, such as ``tune the injector,'' and a machine in an unknown state. The agent reads the charge monitors along the injector chain and compares each reading with the archived values in normal operation for the machine configuration currently loaded (Appendix~\ref{app:als-knobs} gives the January to June 2026 medians).
Based on this, the agent can take two paths. If there is no gun charge, a staged start-up is warranted, in which the procedures are ordered so that each stage has beam to work with before the next begins. If beam reaches every monitor but the charge at the end of the chain is low, a close-bounds refinement of the five RF phases is needed (Appendix~\ref{app:als-knobs}).
There is no fixed threshold for low charge. The agent makes this judgment from the archived values.

The plan is a machine-readable run configuration of the kind the optimization service accepts: objective, variables with bounds, step limit, algorithm, and any surrogate configuration.
Bounds are the part of that configuration where an agent can do the most damage.
The rule for them is fixed.
Each variable is given \qty{+-5}{\percent} of its operational range, centered on the live readback, which can differ from the setpoint, and the window is cut where it would leave the operational range.
The narrowing is what makes an unattended sweep of RF phases acceptable, since the operational range covers every value that the control system accepts and is much wider than what a search should explore in thirty iterations.
For the refinement reported in the main text, the agent chose extremum seeking~\cite{ref:scheinker-es}. The deployment memory (Appendix~\ref{app:als-memory}) listed it as the preferred option, because it had succeeded in earlier ALS runs. The plan also gave the reason shown to the operator: extremum seeking suits local fine-tuning on noisy objectives and needs no prior data or model of the machine.

The operator is involved at two gates only.
The first gate is before the run. The composed configuration is presented field by field, and approving it dispatches the run.
The second gate is at the end of the run. The service saves the machine state when a run starts, and the operator either accepts the final setpoint or reverts the machine to the saved state.
So a run has no lasting effect unless the operator explicitly accepts it.
The run goes through the same optimization service~\cite{ref:apex} that the single-click procedures use.
The service checks each proposed point against the variable ranges and the maximum step size.

Run termination returns a structured summary: the initial and best objective values, their difference and its fraction of the objective's target, whether the best point improved on the initial state, the number of iterations evaluated, and the five best distinct points with each knob's change from its initial value, together with a short text digest of the same.
The follow-up of Fig.~\ref{fig:als}b was composed from this summary, for the reasons given in Sec.~\ref{subsec:als}. The two runs optimized different quantities, the BTS charge and the booster charge at extraction, so their objective values are not directly comparable, and the follow-up is judged only against its own first evaluation.

Sampling the whole window has a cost on the beam.
In evaluations 2 to 6 of the follow-up, the booster charge at extraction fell to between 0.01 and \qty{0.16}{\nano\coulomb}, and 10 of the 36 evaluations were below \qty{0.5}{\nano\coulomb} (Fig.~\ref{fig:als}b).
This is why the window is held to \qty{+-5}{\percent}: it keeps the optimizer from wandering far from the working point, so that a poor sample stays close to settings that deliver beam.
Despite the losses, the run recovered within the same window, and from evaluation 20 on its five-point median stayed near \qty{1.0}{\nano\coulomb}.
\label{appendix}

\clearpage

\bibliography{references}

\end{document}